\documentclass[11pt]{article}
\pdfoutput=1

\usepackage{jheppub}
\usepackage{rotating}
\usepackage{enumitem}
\usepackage{wrapfig,comment}
\usepackage[left=5cm,right=0cm,top=5cm,bottom=1cm,footskip=1cm]{geometry}

\usepackage{amsfonts}
\usepackage{amsmath}
\usepackage{slashed}
\usepackage{amssymb}
\usepackage{latexsym}
\usepackage{multirow}
\usepackage{hyperref}
\usepackage{enumitem}
\usepackage{mathtools}
\hypersetup{colorlinks=true,citecolor=red,linkcolor=magenta,urlcolor=blue}
\usepackage{relsize}
\usepackage{booktabs}
\usepackage{subfigure}
\usepackage{cleveref}
\usepackage{fancyhdr}
\usepackage{float}
\usepackage{graphicx}
\usepackage{microtype}
\usepackage{tabularx}
\usepackage{xcolor}
\usepackage{bbm}
\usepackage{orcidlink}
\usepackage{wrapfig}
\usepackage{siunitx,adjustbox,bm}
\usepackage[bottom]{footmisc}
\usepackage{soul}

\DeclareMathOperator*{\argmax}{arg\,max}

\usepackage{physics}
\renewcommand{\IJ}{\text{IJ}{}}

\newcolumntype{C}{>{$}c<{$}}
\newcolumntype{L}{>{$}l<{$}}
\newcolumntype{R}{>{$}r<{$}}

\title{Resonance-HEFT complementarity with triboson final states}
\preprint{KA-TP-34-2026}
\author[a,b]{Anisha\orcidlink{0000-0002-5294-3786},}
\author[c]{Christoph Englert\orcidlink{0000-0003-2201-0667},} 
\author[c]{Karim Kandeel\orcidlink{0009-0001-9407-120X},}
\author[c]{and Alexander Oh\orcidlink{0000-0001-9025-0422}}
\affiliation[a]{Institute for Theoretical Physics, Karlsruhe Institute of Technology, Wolfgang-Gaede-Str. 1,\\76131 Karlsruhe, Germany}
\affiliation[b]{Institute for Astroparticle Physics, Karlsruhe Institute of Technology,\\76344 Eggenstein-Leopoldshafen, Germany}
\affiliation[c]{Department of Physics \& Astronomy, University of Manchester, Oxford Road,\\Manchester M13 9PL, United Kingdom}
\emailAdd{anisha@kit.edu}
\emailAdd{christoph.englert@manchester.ac.uk}
\emailAdd{karim.kandeel@manchester.ac.uk}
\emailAdd{alexander.oh@manchester.ac.uk}
\abstract{We investigate tri-boson production at the Large Hadron Collider within Higgs effective field theory with an emphasis on complementarity with resonance searches in weak-scale relevant scattering processes and in the alignment limit of the Higgs sector. Similar to scenarios where Higgs boson coupling modifications are compensated by additional resonances, non-resonant anomalous gauge boson observations can be correlated with direct search sensitivity via the inverse amplitude method, providing a unitarity-based criterion for the phenomenological value of an effective field theory-based analysis. We find that triboson production, indeed, is critical to informing exotic weak BSM in the limit of an SM-like Higgs boson interaction sector. Constraints limit unitarity-related exotics increasingly towards the narrow-width approximation. On the one hand, this demonstrates the added value that triboson production brings to the BSM programme at the LHC. On the other hand, our results indicate that targeted resonance searches remain powerful probes of new interactions in weak channels.
}

\begin{document}
\maketitle
\flushbottom
\allowdisplaybreaks

\section{Introduction}
\label{sec:intro}
Searches for new physics, in particular at the energy frontier currently explored at CERN's Large Hadron Collider (LHC), divide into the direct search for exotic particles beyond the Standard Model (SM) and the precise measurement of SM-predicted correlations to reveal the presence of new interactions indirectly. While it is fair to say that neither approach has led to the desired discovery of physics beyond the SM (BSM) yet, the precision programme that becomes increasingly possible at the LHC will enable the study of SM correlations with unprecedented precision.

Motivated approaches to widen the correlation patterns predicted by the SM are consistently expressed in terms of effective field theories (EFTs)~\cite{Weinberg:1978kz}. This approach constitutes a symmetry-inspired avenue to capture departures from the SM with a theoretically well-defined perturbative approach. Standard Model EFT~(SMEFT)~\cite{Grzadkowski:2010es,Brivio:2017vri} interpretations have quickly become community standards to frame experimental sensitivities in ways that can phenomenologically inform theoretical investigations. An alternative approach treats the Higgs boson independent from the electroweak scale~\cite{Longhitano:1980tm,Feruglio:1992wf,Appelquist:1993ka,Alonso:2012px}, which offers greater theoretical and experimental flexibility compared to SMEFT, e.g.~\cite{Brivio:2013pma,Brivio:2016fzo,Herrero:2022krh,Anisha:2024ryj}, or an improved convergence behaviour when the EFT informs a full theory~\cite{Helset:2020yio,Dittmaier:2021fls,Dittmaier:2026nnb}.

The two approaches rest on different parametrisations of electroweak symmetry breaking (EWSB). SMEFT assumes that the observed Higgs boson and the three Goldstone bosons that become the longitudinal polarisations of the $W^\pm$ and $Z$ bosons form a single $SU(2)_L$ doublet, as they do in the SM, whereas HEFT relaxes this assumption. In HEFT, the Goldstone bosons and the Higgs boson are treated as independent objects, with the latter an electroweak singlet~\cite{Longhitano:1980tm,Feruglio:1992wf,Appelquist:1993ka,Alonso:2012px}. SMEFT is the appropriate description when new states can be pushed parametrically above the electroweak scale, whereas HEFT, which contains SMEFT as a parametric limit, is appropriate when they cannot be decoupled from it and therefore appear below about $4\pi v \sim 3~\text{TeV}$, see e.g.~\cite{Manohar:1983md,Falkowski:2019tft}.

An underlying strongly-coupled EWSB sector with new strong dynamics is the classic motivation for this second case~\cite{Cohen:2020xca}. A template is Quantum Chromodynamics, whose strong interactions spontaneously break the chiral symmetry of the light quarks, so that the pions emerge as the (pseudo) Nambu-Goldstone bosons, and heavier composite states such as the $\rho(770)$ appear at higher energies. If EWSB arises from similar dynamics, the longitudinal $W^\pm$ and $Z$ bosons play the role of the pions of a new strongly-coupled sector; new resonances are expected in the TeV region~\cite{Weinberg:1975gm,Susskind:1978ms}. With the discovery of a light, SM-like Higgs boson~\cite{ATLAS:2022vkf,CMS:2022dwd}, the most prominent realisations are composite Higgs models, in which the Higgs boson is itself a pseudo-Nambu-Goldstone boson of the new sector, which explains why it is much lighter than the other resonances~\cite{Kaplan:1983fs,Agashe:2004rs,Panico:2015jxa}. The Higgs couplings of these models approach their SM values when the breaking scale $f$ of the strong sector is much larger than $v$~(for a review see~\cite{Contino:2010rs}). SMEFT can be recovered in typical scenarios~\cite{Alonso:2016btr,Alonso:2016oah}, while HEFT provides the more general description when $f$ does not need to be far above $v$~\cite{Buchalla:2014eca,Cohen:2020xca}. 

Whilst we adopt the latter point of view in this work, EFT measurements ultimately seek to inform more profound theories of particle interactions than the SM or an EFT parametrisation for its own sake. Potential EFT observations at large invariant masses could be the first sign of a richer BSM spectrum of a UV completion of the SM. The appearance of such resonances in weak final states is necessarily linked to unitarity conservation at large scattering energies. For instance, any deviation of the observed 125 GeV boson's couplings from its SM values reintroduces a high-energy unitarity problem that is mended by additional resonances unless perturbativity no longer applies. In strongly-interacting theories, the presence of resonances can also be already encoded in the observed values of low-energy constants of an EFT formulation. The inverse amplitude method (IAM)~\cite{Truong:1991gv, ref:Original_IAM, Dobado:1989qm,Dobado:1992zs,Dobado:1996ps} makes this statement mathematically precise; its application contributed to the clarification of the sigma meson (or $f_0(500)$) within chiral perturbation theory (see~\cite{Pelaez:2015qba} for a review). Applied to the scattering of longitudinal gauge bosons in HEFT, the same method relates the coefficients of the chiral dimension-four operators to the masses and widths of the resonances of a strongly-coupled EWSB sector~\cite{Delgado:2017cls}.

Unitarity motivates multiple electroweak gauge bosons as phenomenological avenues for new physics discoveries at colliders. Resonances that contribute to the unitarisation of massive longitudinal gauge boson scattering can be observed in weak boson fusion analyses, where their phenomenology can be directly related to the observed Higgs boson signal strength~\cite{Englert:2015oga,Englert:2026hlr}. If the 125 GeV Higgs couplings are closely aligned with the SM values, these searches become less constraining. A different avenue is the presence of anomalous gauge interactions, a priori unrelated to the Higgs interactions, and therefore well captured by the HEFT approach. In this instance, context with unitarity as a broad assumption of realistic new physics models can be established with the IAM. Weak boson fusion remains a viable avenue to probe these interactions~\cite{Delgado:2017cls, Garcia-Garcia:2019aio, Delgado:2019ucx,Kilian:2014zja}, but additional sensitivity is provided by triple gauge boson production. These processes do not exhibit a large sensitivity to Higgs boson coupling modifiers but receive large pulls from anomalous gauge boson interactions. The interplay and complementarity of tri-boson searches with weak boson fusion analysis becomes transparent for SM-like Higgs boson interactions, with triple gauge boson production offering a plethora of kinematic handles to facilitate sensitivity optimisation. On top of that, it has also been demonstrated that triple gauge boson final states add considerable information to global SMEFT fits~\cite{Celada:2024cxw}. 

This motivates us to consider triple gauge boson production within the HEFT. For concreteness, we consider $WWZ$ production as a representative process that offers sensitivity to a number of chiral dimension-four~\cite {Buchalla:2013eza} interactions. In deriving constraints from currently available experimental data, we implement a dedicated statistical approach, which, on a technical level, enables a fast and scalable way to obtain limits on HEFT operators. This approach can be readily generalised to other model fits. We can then quantify how much complementarity can be expected between non-resonant new physics searches and direct resonance searches when these are linked through the broad unitarity framework spelt out by the IAM.

Our paper is organised as follows: In Sec.~\ref{sec:heftlag}, we review the representative bosonic HEFT interactions that are relevant to our analysis. We also briefly outline how chiral dimension-four coefficients affect unitarity of massive, longitudinal weak boson scattering, which motivates the unitarisation procedure reviewed in Sec.~\ref{sec:iam}. The fit methodology is detailed in Sec.~\ref{sec:limits} with results presented in Sec.~\ref{sec:results}. Specifically, in Sec.~\ref{sec:LHC_resonances}, we compare the indirect limits to realisations of elastic unitarity. We provide conclusions in Sec.~\ref{sec:conc}.

\section{The HEFT Lagrangian, weak boson scattering and $WWZ$ processes}
\label{sec:heftlag}
We follow closely the notations of  Refs.~\cite{Alonso:2012px,Brivio:2016fzo,Herrero:2020dtv,Herrero:2021iqt}, and introduce the leading chiral dimension-two~\cite{Buchalla:2013eza,Buchalla:2014eca} HEFT Lagrangian. $W^{a}_{\mu}$ and $B_{\mu}$ are the SM's $SU(2)_{L} \times U(1)_{Y}$ gauge fields in the following. In HEFT, the Goldstone bosons $\pi^{a}$ are collected into a $[SU(2)_L\times SU(2)_R]/SU(2)_{R+L}$ Callan-Coleman-Wess-Zumino model~\cite{Coleman:1969sm,Callan:1969sn},
\begin{equation}
	U(\pi^{a}) = \exp\left({i \pi^{a} \tau^{a}/v}\right)\,,
 \end{equation}
with the Pauli matrices $\tau^{a}, a= 1,2,3$. The Goldstone field $U$ transforms as $U\to L U R^\dagger$ under $L\in SU(2)_L$ and $ R\in SU(2)_R \supset U(1)_Y$ and can be expanded into,
\begin{equation}
	U(\pi^{a}) =  {\mathbbm{1}}_{2} + i \frac{\pi^{a}}{v} \tau^{a} - \frac{2G^{+}G^{-} + G^{0} G^{0}}{2 v^2}  {\mathbbm{1}}_{2} + \dots \,,
\end{equation}
where $ G^{\pm} = ( \pi^{2} \pm i \pi^{1} )/\sqrt{2}$ and $ G^{0} = -\pi^{3}$. The $SU(2)_L\times U(1)_Y$ direction is gauged with the covariant derivative,
\begin{equation}
D_{\mu}U = \partial_{\mu} U + i g \frac{  \tau^{a} }{2} W^{a}_{\mu}\, U -i g' U\, B_{\mu}\frac{\tau^{3}}{2} \,,
\end{equation}
giving rise to the usual charge and mass eigenstates $W^\pm, Z, A$ after symmetry breaking. With these definitions, the chiral-dimension two effective Lagrangian reads,
\begin{subequations}
\label{eq:heftlo}
\begin{multline}
	\mathcal{L}_2 = - \frac{1}{4} W^{a}_{\mu \nu} W^{a\mu \nu} -  \frac{1}{4} B_{\mu \nu} B^{\mu \nu} + {\cal{L}}_{\text{ferm}}+ \mathcal{L}_{\text{Yuk}} \\+ \frac{ v^2}{4} \mathcal{F}_{H} \,\text{Tr}[D_{\mu} U^{\dagger} D^{\mu} U]   
	+ \frac{1}{2} \partial_{\mu} H \partial^{\mu} H - V(H) \,,
\end{multline}
which makes clear the iso-singlet property of the Higgs boson in HEFT that enables uncorrelated multi-Higgs interactions via
\begin{equation}
\mathcal{F}_{H} = \left(1+ 2a\frac{h}{v}  + b\frac{h^2}{v^2} + \mathcal{O}\big(\frac{h^n}{v^n}\big) \right)\,.
\end{equation}
\end{subequations}
$a$ and $b$ control the $hVV$ and $hhVV$ couplings and therefore carry the same physical meaning as $\kappa_V$ and $\kappa_{2V}$, respectively, in the $\kappa$ framework~\cite{LHCHiggsCrossSectionWorkingGroup:2011wcg}, which we fix to unity throughout this work. $V({h})$, ${\cal{L}}_{\text{ferm}}$, and $\mathcal{L}_{\text{Yuk}}$ are the Higgs potential, the fermion-gauge and fermion-Yukawa interactions, respectively, that we also choose as SM-like in our analysis.

For the triboson production processes considered in this work, the Higgs contributions are subdominant and the process is predominantly sensitive to new Lorentz structures that arise in the weak gauge sector as part of the higher-dimensional chiral expansion of HEFT. These arise formally through radiative corrections~\cite{Buchalla:2017jlu,Herrero:2021iqt,Herrero:2022krh,Buchalla:2025ign}. In a bottom-up approach, they can, however, be understood as ad hoc parameters subject to theoretical consistency constraints (see, e.g., Refs.~\cite{Anisha:2024xxc,Alonso:2025jvv,Assi:2026vjx,Ge:2026qfa,Brivio:2025yrr}). Following on from the dimension-two interactions, the chiral dimension-four operators are,
\begin{equation}
	\label{eq:chir4op}
	{\cal{L}}_4 = \sum_i a_i {\cal{O}}_i\,,
\end{equation}
bringing the full effective Lagrangian to $\mathcal{L}= \mathcal{L}_2 +\mathcal{L}_4$.
Ignoring custodially-violating operators, only the operators $\mathcal{O}_4$ and $\mathcal{O}_5$ are within the scope of this work and are defined as,
\begin{equation}
\begin{aligned}
\mathcal{O}_4 &\equiv
\text{Tr}\Big[\boldsymbol{\mathcal{V}}^{\mu}
\boldsymbol{\mathcal{V}}^{\nu}\Big]
\text{Tr}\Big[\boldsymbol{\mathcal{V}}_{\mu}
\boldsymbol{\mathcal{V}}_{\nu}\Big], \\
\mathcal{O}_5 &\equiv
\text{Tr}\Big[\boldsymbol{\mathcal{V}}^{\mu}
\boldsymbol{\mathcal{V}}_{\mu}\Big]
\text{Tr}\Big[\boldsymbol{\mathcal{V}}^{\nu}
\boldsymbol{\mathcal{V}}_{\nu}\Big]\,,
\end{aligned}
\end{equation}
where $\boldsymbol{\mathcal{V}}_{\mu} = (D_{\mu}U)U^{\dagger}$. $\mathcal{O}_4$ and $\mathcal{O}_5$ are built from the Goldstone matrix $U$ alone and are therefore directly connected to the unitarity of longitudinal gauge boson scattering, $V_LV_L\to V_LV_L$ with $V=W,Z$ via the Goldstone Equivalence Theorem (ET). 

In the ET limit, at energies well above the $W$, $Z$, $h$ masses, the tree-level longitudinal weak boson scattering (WBS) $V_LV_L\to V_LV_L$ amplitudes can be expressed as functions of (see e.g.~\cite{Lee:1977eg,Delgado:2013hxa}),
\begin{equation}
	\label{eq:amp_growth}
	\mathcal{A}(s,t,u) = (1-a^2)\,\frac{s}{v^2} + \frac{4}{v^4}\left[2a_5\,s^2 + a_4\left(t^2+u^2\right)\right]\,,
\end{equation}
where $s$, $t$ and $u$ are the usual Mandelstam variables.\footnote{These amplitudes are only relevant for the phenomenological scaling of the full partonic cross sections in the kinematic regime described by the effective $W$ approximation~\cite{Dawson:1984gx}. For triboson production, the high-energy behaviour is controlled by inelastic $2\to 3$ amplitudes (see also~\cite{Gomez-Ambrosio:2022qsi, Anisha:2024ryj}). However, the use of $2 \to 2$ amplitudes is justified when considering resonant extensions, which will prove relevant in due course. Moreover, for scalar dimension-8 SMEFT operators analogous to $a_4$ and $a_{5}$ structures, the $2\to 3$ partial-wave amplitudes grow as $s^{3/2}$ rather than $s^2$ leading to weaker constraints as discussed in~\cite{Eboli:2026ccq}.} For a SM value of the Higgs boson couplings $a=1$, the growth at chiral dimension two disappears -- a central feature of renormalisable field theories with spontaneous symmetry breaking~\cite{Cornwall:1974km}. By now, the $W$ and $Z$ couplings of the 125 GeV boson are known to agree with the SM at the 10\% level~\cite{ATLAS:2022vkf,CMS:2022dwd}. The correlation of Higgs coupling variations within these uncertainties and the related appearance of unitarising resonances is discussed elsewhere~\cite{Abu-Ajamieh:2020yqi,Mohan:2015doa,Thamm:2015zwa,Englert:2015oga,Englert:2026hlr}. In the following, we will set $a=b=1$, which amounts to a one-loop fixed point in the RGE flow of HEFT~\cite{Delgado:2013hxa,Herrero:2021iqt}.

The terms $a_4$ and $a_5$ introduce new high-energy effects that cannot be mended by modifications of SM parameters or chiral dimension-two parameters. For $a=b=1$, the one-loop correction of order $s^2$ to this amplitude (which is a function of $b$) vanishes as well~\cite{Delgado:2013hxa}, leaving $a_4$ and $a_5$ as the only sources of energy growth at this order. This defines a particular scenario where the Higgs boson couples to the gauge bosons as in the SM, and the first departure appears in the self-interactions of the longitudinal gauge bosons. In HEFT, these interactions arise at the first non-trivial order of the chiral expansion, whereas in SMEFT the corresponding contact interactions first appear at mass dimension eight~\cite{Eboli:2016kko}. HEFT is therefore a natural framework to study these effects.

If non-zero $a_4,a_5$ arise in the low energy limit of a more complete UV theory, new particle thresholds need to appear to restore unitarity to some extent, an expectation motivated in close analogy to the $\rho(770)$ and $f_0(500)$ in pion-pion scattering~\cite{ref:IAM_QCD_mesons,Pelaez:2015qba}. The properties of these particles are tied to the microscopic parameters of the strongly interacting theory that determine the EFT's low-energy constants. The coefficients of the chiral dimension-four operators are dominated by resonance contributions~\cite{Ecker:1988te}, and extending this observation, $a_4$ and $a_5$ carry information on the heavy states of a potentially strongly-interacting electroweak sector~\cite{Pich:2016lew}. The IAM, which we quickly review in the next section, turns this connection into a quantitative prediction by mapping each point of the $(a_4,a_5)$ plane onto the masses and widths of the resonances that restore unitarity.

\section{Unitarisation and the IAM}
\label{sec:iam}
The effective chiral Lagrangian (EChL) description of the electroweak symmetry-breaking sector is expected to hold up to a cutoff $\Lambda \simeq 4\pi v \sim 3$~TeV~\cite{Gavela:2016bzc,Buchalla:2013eza}, its perturbative predictions for the scattering of longitudinally polarised electroweak gauge bosons grow with energy and eventually violate partial-wave unitarity, signalling the breakdown of the naive momentum expansion~\cite{ref:W_L_breaks_unitarity}. Unitarisation methods restore this fundamental property of the $S$-matrix while preserving the low-energy behaviour dictated by the EFT, and among them the Inverse Amplitude Method (IAM) is singled out by its dispersive nature. Given the chiral expansion of an elastic partial wave with fixed isospin and angular momentum, $t(s) \simeq t^{(2)}(s) + t^{(4)}(s)$, where $t^{(2)}(s)$ is the leading-order $O(p^2)$ contribution from tree-level chiral dimension-two diagrams and $t^{(4)}(s)$ is the next-to-leading-order $O(p^4)$ contribution, comprising one-loop diagrams with vertices from the $O(p^2)$ chiral Lagrangian and tree-level diagrams from the $O(p^4)$ chiral Lagrangian, the IAM,
\begin{equation}
t_{\text{IAM}}= \frac{(t^{(2)})^2}{t^{(2)}-t^{(4)}}
\end{equation}
follows from a dispersion relation for the inverse amplitude, whose elastic right-cut discontinuity is fixed exactly by unitarity, $\text{Im}~t = \sigma |t|^2$~\cite{Dobado:1996ps, ref:same_derivation_for_lighthiggs}. By construction, $t_{\text{IAM}}$ satisfies elastic unitarity exactly, reproduces the chiral expansion when re-expanded at low energies, and possesses the analytic structure required to continue the amplitude to the second Riemann sheet~\cite{Oller:1998hw,Pelaez:2015qba}. Poles found there are naturally interpreted as dynamically generated resonances, with mass and width defined by the pole position, $s_{\text{pole}}= (M -i\Gamma/2)^2$. The method was developed and validated in low-energy QCD, where the unitarised one-loop chiral amplitudes successfully generate the $\rho(770)$ and $f_0(500)$ resonances of $\pi\pi$ scattering with their physical properties~\cite{ref:IAM_QCD_mesons}.

The IAM has been applied extensively to the electroweak case, first for the Higgsless strongly interacting scenario~\cite{Dobado:1989gr, Dobado:1990am, Dobado:1999xb} and after the Higgs discovery within the EChL with a light Higgs (HEFT), where the resonances emerging in the different custodial isospin–spin channels \IJ~are controlled by the leading-order parameters $a$ and $b$ and by the next-to-leading-order chiral couplings, in particular $a_4$ and $a_5$ for longitudinal gauge-boson scattering~\cite{Delgado:2015kxa, Espriu:2014jya, Delgado:2013loa, Delgado:2013hxa, Espriu:2013fia, Espriu:2012ih}. In this work, we adopt the ``quasi-exact'' implementation of the IAM~\cite{Delgado:2017cls,Garcia-Garcia:2019aio,Espriu:2012ih,Espriu:2014jya}, which is required by the scenario considered here. In the strict ET limit, $s\gg m_V^2,m_h^2$, the longitudinal gauge bosons are replaced by massless Goldstone bosons, and the IAM pole position can be solved analytically, giving closed-form expressions for the masses and widths of the resonances in terms of $a$, $b$, $a_4$ and $a_5$~\cite{Delgado:2013loa, Delgado:2013hxa}. These expressions inherit the factor $(1-a^2)$ of the leading-order partial wave (cf.~Eq.~\eqref{eq:amp_growth}), together with the combination $(a^2-b)$ entering at one loop, and they become singular for $a=b=1$. The reason is that the leading-order ET partial wave vanishes identically, $t^{(2)}=0$, whereas the IAM is built from the expansion of the inverse amplitude, $1/t\simeq\big(t^{(2)}-t^{(4)}\big)/\big(t^{(2)}\big)^2$, which requires $t^{(2)}\neq0$. Consequently, the case $a=1$ cannot be treated with the IAM in the ET framework~\cite{Delgado:2017cls}. The quasi-exact implementation avoids this problem by building the partial waves from EChL amplitudes with massive external gauge bosons. Then $t^{(2)}$ is the non-vanishing tree-level longitudinal amplitude of the SM, the IAM stays well defined, and it generates resonances driven entirely by $a_4$ and $a_5$~\cite{Delgado:2017cls, Garcia-Garcia:2019aio, Delgado:2019ucx}. We scan the $(a_4,a_5)$ parameter space at fixed $a=b=1$ and locate the poles of the unitarised scalar--isoscalar ($\IJ=00$), vector--isovector ($\IJ=11$) and scalar--isotensor ($\IJ=20$) partial waves using the \texttt{Fortran} program of Ref.~\cite{Espriu:2014jya}. These poles restore unitarity in longitudinal vector-boson scattering, and their positions give the masses and widths of the associated resonances. For more details on the IAM, we refer the reader to Appendix~\ref{appendix:iam}.

Finally, custodial isospin arguments fix the final states to which each resonance couples (see Appendix~\ref{appendix:iam}). The scalar couples to longitudinal $W^+W^-$ and $ZZ$, in a ratio of about 2:1. The neutral member of the vector triplet couples to $W^+W^-$ but not to $ZZ$, and its charged members couple to $W^\pm Z$. The isotensor states couple to $W^+W^-$, $ZZ$ and $W^\pm Z$, and they are the only ones that couple to $W^\pm W^\pm$.

\section{Analysis}
\subsection{Event generation}
\label{sec:eventgen}
We generate triboson $WWZ$ production with fully leptonic decays, $p p \to W^\pm W^\mp Z \, (W^\pm \to l^\pm \nu_l, \, W^\mp \to l^\mp \bar{\nu}_l,\, Z\to l^\pm l^\mp  )$ where $l=e,\mu$ is a light flavour lepton, at leading order (LO) accuracy using the Monte Carlo (MC) event generator \textsc{MadGraph\_aMC@NLO}~\cite{ref:MG} to simulate collisions at the LHC. A custom Universal Feynrules Output (UFO)~\cite{ref:UFO} model implementing the full $\mathcal{L}_2 + \mathcal{L}_4$ HEFT basis is interfaced with the event generator. The UFO model was validated against the results of~\cite{Herrero:2022krh}. Proton--proton collisions generating the hard process are simulated at a centre-of-mass energy of 13 TeV, and partons are showered using \textsc{Pythia8}~\cite{Sjostrand:2007gs,Sjostrand:2014zea}. We disregard multi-parton interactions as they are not limiting factors in the final states we consider.

We furthermore rely on the five-flavour scheme, where the bottom quark is treated as massless and as part of the parton luminosities. The \textsc{Lhapdf}~\cite{Buckley:2014ana} \texttt{CT14lo} parton distribution function set~\cite{Dulat:2015mca} is used in both the hard process simulation and in parton showering. Finally, several samples of events are generated with various values of ($a_4$,$a_5$) from Eq.~\eqref{eq:chir4op}. 

Events are selected using \textsc{Rivet}~\cite{Buckley:2010ar} and the kinematic criteria outlined by the ATLAS collaboration for the four-lepton final state in~\cite{ref:ATLASVVZ}. To emulate the cleanest signal-background ratio, only events with different-flavour lepton pairs as daughters of $W$-bosons were selected as outlined for the ``DF'' signal region in \cite{ref:ATLASVVZ}. Finally, differential cross--section binned--distributions of the scalar sum of charged leptons in the final state, $\sum p_{T}^{\ell}$, were constructed for each sample of events. For all the produced samples, a common normalisation factor to the cross section was applied such that the theoretical event yield reflects the expected event yield of a full ATLAS run--2\text{+}run--3 integrated luminosity corresponding to a value of $479 \, \text{fb}^{-1}$~\cite{ref:ATLASLuminosity} as recorded by ATLAS.

We do not simulate background processes. In the four-lepton channel of Ref.~\cite{ref:ATLASVVZ}, whose selection we follow, the background is dominated by $ZZ$ production, with significantly smaller contributions from $t\bar{t}Z$ and from other processes with misidentified leptons. Neglecting these backgrounds is nevertheless a reasonable approximation for our purpose. They do not depend on $a_4$ and $a_5$ at leading order, and our sensitivity to these coefficients comes from the high-energy tail of the distribution, where these SM processes are suppressed. This will be further discussed and corroborated by our results in Sec.~\ref{sec:constraints}.

Our samples are generated at LO in QCD, while the next-to-leading order (NLO) QCD corrections to $WWZ$ production are large. For fixed renormalisation and factorisation scales $\mu=\xi\, m_Z$, Ref.~\cite{Hankele:2007sb} finds an NLO-to-LO ratio ($K$-factor) between 1.7 at large scales and 2.2 at small scales. These corrections arise mainly from additional QCD radiation off the incoming quarks and do not involve the electroweak vertices modified by $a_4$ and $a_5$. We therefore rescale the SM and anomalous contributions by a factor of $K=2.0$. Our scale choice, $\mu_R=\mu_F=m_Z$, lies at the small-scale end of this range, so this choice is conservative. The differential $K$-factor also grows with the lepton transverse momentum~\cite{Hankele:2007sb}, so a constant factor further underestimates the yield in the high $\sum p_T^\ell$ tail where our sensitivity is expected to lie.

\subsection{Statistical interpretation and limit setting}
\label{sec:limits}
\renewcommand{\d}{\text{d}}
After binning the differential cross section distribution of the observable $\Theta$, the expected yield in bin $k$, $\frac{\d\sigma_k}{\d\Theta}$, was parametrised according to,
\begin{equation}
\frac{\d\sigma_k}{\d\Theta}(a_4,a_5) = \frac{\d\sigma^{(0)}_k}{\d\Theta} + a_4 \frac{\d\sigma^{(1)}_k}{\d\Theta} + a_5 \frac{\d\sigma^{(2)}_k}{\d\Theta} + a_4 a_5 \frac{\d\sigma^{(3)}_k}{\d\Theta} + a^2_4 \frac{\d\sigma^{(4)}_k}{\d\Theta} + a^2_5 \frac{\d\sigma^{(5)}_k}{\d\Theta} \, ,
\label{eq:FitFunction}
\end{equation}
where superscripts denote different contributions to the cross section. For each bin, the yields are fitted to this function. We retain both the linear and quadratic dependence on the chiral dimension-4 HEFT coefficients $a_{4}$ and $a_{5}$. The squared $O(p^4)$ contributions formally enter at the same chiral order as the interference between the $O(p^2)$  and $O(p^6)$ amplitudes, which were ignored in this work. The study of these $O(p^6)$ operators that generate genuine quartic gauge interactions~\cite{Eboli:2016kko} need a dedicated investigation. Nonetheless, the operators with structures similar to $a_4$ and $a_5$ are expected to show an interference suppression analogous to that between $O(p^2)$ and $O(p^4)$, discussed in Sec.~\ref{sec:constraints}.

With the expected yield parametrised in terms of the HEFT coefficients via the fit function, in order to quantify sensitivity, a Poissonian likelihood function is constructed,
\begin{equation}
L(\{\mathbf{a}\})= \prod_{k} \text{exp}(-\lambda_k(\mathbf{a}))\frac{\lambda_k(\mathbf{a})^{n_k}}{n_k!} \,, 
\label{eq:likelihood}
\end{equation}
where $k$ labels the bins, $\mathbf{a}$ packages the coefficients into a vector for convenience, $n_k$ is the expected yield assuming a SM hypothesis and $\lambda_k$ is the expected yield assuming a BSM hypothesis. With the aid of an optimiser, \texttt{optimistix}~\cite{ref:Optimistix}, we find the maximum likelihood,
\begin{equation}
\hat{\mathbf{a}} \equiv \argmax_{\mathbf{a}} (L(\{\mathbf{a}\}))\,.
\end{equation}
A test statistic, $q$, defined as, 
\begin{equation}
q(\mathbf{a}) = -2\, \text{log}\left(\frac{L(\{\mathbf{a}\})}{L(\{\hat{\mathbf{a}}\})}\right)\,,
\end{equation}
is then calculated~\cite{Cowan:2010js}. This construction of the test statistic is often called \emph{profiling} over the parameters of interest (POI), $\mathbf{a}$ in our case. To set limits on $\mathbf{a}$, one typically invokes Wilks' theorem~\cite{Wilks:1938dza} that states that $q$ follows a $\chi^2$ distribution with a number of degrees of freedom equal to $\text{dim}(\mathbf{a})$ under certain regularity conditions. The problem then reduces to finding the set of values (contour) of the POI that satisfy $q(\mathbf{a})= C$, where $C$ is a constant determined by integrating the $\chi^2$ distribution according to the required confidence level. However, as shown in~\cite{ref:CoverBases}, including the quadratic and cross terms in the fit function, Eq.~\eqref{eq:FitFunction}, may lead to violation of Wilks' theorem as these regularity conditions may no longer be met. To address this, we invoke pseudo--experiments (also known as ``method of toys''). An outline of our approach alongside a discussion of our exclusion contour finding algorithm is given in appendix~\ref{appendix:limit_setting}. Lastly, scalar, vector and isotensor resonances are localised in a fine grid of the ($a_4$, $a_5$) parameter space within the 99.7\% CL region according to the IAM outlined in Sec.~\ref{sec:iam}.

\section{Results and discussion}
\label{sec:results}
\subsection{Expected constraints on $a_4$ and $a_5$}
\label{sec:constraints}

\begin{figure}[!b]
  \centering
  \includegraphics[width=0.48\textwidth]{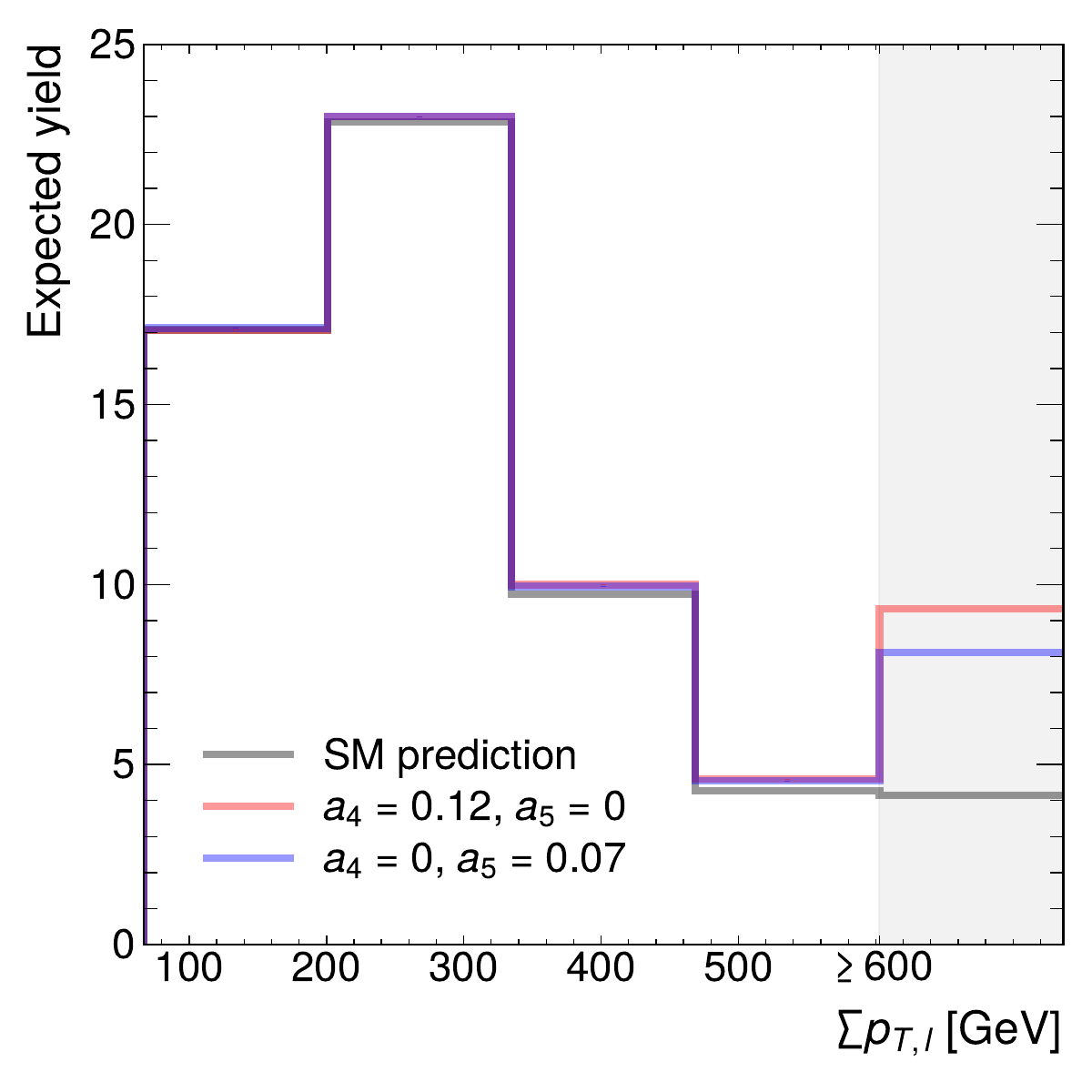}
\caption{Expected event yield distribution of $\sum p_{T}^{\ell}$ for the SM (grey) and for the benchmark points $(a_4,a_5)=(0.12,0)$ (red) and $(0,0.07)$ (blue), normalised to $479~\text{fb}^{-1}$ at $\sqrt{s}=13$ TeV. The overflow bin (shaded) includes all events with $\sum p_{T}^{\ell}\geq 600$ GeV.}
  \label{fig:distribution}
\end{figure}

Figure~\ref{fig:distribution} shows the expected event yield distributions of the scalar sum of the transverse momenta of all charged leptons in the final state, $\sum p_{T}^{\ell}$, for the SM and for two benchmark points, $(a_4,a_5)=(0.12,0)$ and $(0,0.07)$, normalised to $479~\text{fb}^{-1}$. The anomalous couplings leave the bulk of the distribution essentially unchanged. In the two lowest bins, $\sum p_{T}^{\ell}\lesssim 340$ GeV, which contain most of the roughly 60 expected SM events, the yields change by only a few per cent. The deviation grows steadily with $\sum p_{T}^{\ell}$. In the overflow bin, $\sum p_{T}^{\ell}\geq 600$ GeV, the expected yield rises by almost an order of magnitude, from about 4 events in the SM to about 40 events for either benchmark. The sensitivity of the analysis is therefore driven almost entirely by a handful of events in the high-energy tail. 

This behaviour follows from the physics that $a_4$ and $a_5$ describe. The operators $\mathcal{O}_4$ and $\mathcal{O}_5$ are built solely from the Goldstone matrix $U$. They therefore describe self-interactions of the Goldstone bosons, which, once ``eaten'', become the longitudinal polarisations of the $W$ and $Z$ bosons. In other words, $a_4$ and $a_5$ directly probe the electroweak symmetry-breaking sector. In the unitary gauge, they generate new $WWWW$, $WWZZ$, and $ZZZZ$ quartic gauge couplings but no vertices involving photons, and $WWZ$ production is sensitive to them at tree level through the $WWZZ$ vertex, for example in $q\bar{q}\to Z^{*}\to W^{+}W^{-}Z$. In the SM, cancellations between diagrams with gauge-boson and Higgs-boson exchange keep amplitudes with longitudinally polarised bosons from growing with energy. Non-zero values of $a_4$ or $a_5$ spoil these cancellations. The anomalous amplitudes then grow rapidly with the partonic centre-of-mass energy $\sqrt{\hat{s}}$, while the SM cross section falls. The invariant mass of the triboson system cannot be reconstructed because of the presence of two neutrinos in the final state, but $\sum p_{T}^{\ell}$ is strongly correlated to $\sqrt{\hat{s}}$ and only uses well-measured charged leptons. This makes it a sensitive and experimentally robust proxy for the energy of the hard process.

This also justifies neglecting backgrounds in our analysis (Sec.~\ref{sec:eventgen}). The dominant background, $ZZ$ production, contains no quartic gauge-boson vertex at leading order. $q\bar{q}\to ZZ$ proceeds only through $t$- and $u$-channel quark exchange. The same holds for $t\bar{t}Z$ production and for the processes that give rise to misidentified leptons. These backgrounds are therefore independent of $a_4$ and $a_5$.\footnote{Processes that do contain the quartic gauge vertices, such as $WZZ$ production and electroweak $ZZjj$ production, contribute little to the four-lepton final state and in principle would add to, rather than dilute, the sensitivity.} They add a constant to the expected yield in each bin, which dilutes the sensitivity without changing its dependence on the coefficients. This dilution is limited, because the sensitivity comes almost entirely from the overflow bin, where the anomalous contribution grows with energy while all SM processes, including the backgrounds, fall steeply.

\begin{figure}[!t]
  \centering
  \includegraphics[width=0.48\textwidth]{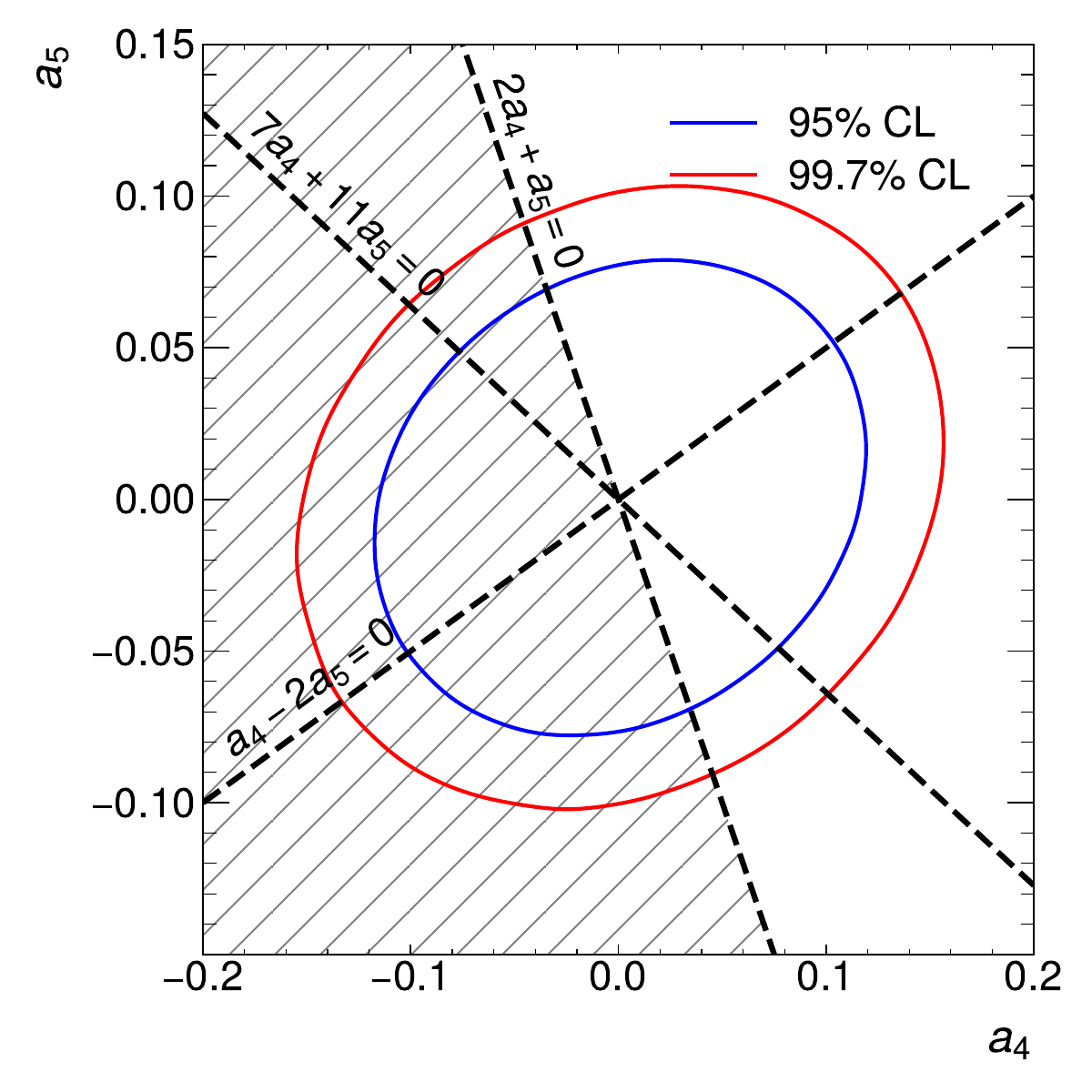}
\caption{Expected exclusion contours in the $(a_4,a_5)$ plane at 95\% CL (blue) and 99.7\% CL (red) from the $\sum p_{T}^{\ell}$ distribution, and $a=b=1$. Bands show the uncertainty of the Gaussian-process interpolation of the toy-based $p$-values. Lines delineate regions where resonances live, as shown in Eq.~\eqref{eq:pwgrowth}, while the shaded region is excluded by the unphysical tensor resonances.}
\label{fig:contours}
\end{figure}

The resulting two-dimensional ($a_4$,$a_5$) expected exclusion contours at 95\% and 99.7\% confidence level (CL) are shown in Fig.~\ref{fig:contours}. Varying one coefficient at a time and fixing the other, we obtain the CL intervals, 
\begin{equation}
\begin{split}
 -0.117 < a_4 < 0.119\,, &\quad  -0.078 < a_5 < 0.079 \quad \text{(95\% CL)}\,,\\ 
 -0.155 < a_4 < 0.157\,, &\quad\hspace{1.67cm}  |a_5| \lesssim 0.102 \quad \text{(99.7\% CL)}\,. 
\end{split}
\end{equation} 
The uncertainty from the Gaussian-process interpolation of the $p$-value surface (to obtain the contours in Fig.~\ref{fig:contours}) is negligible on the scale of the plot. The contours are nearly centred on the SM point. This shows that the terms linear in $a_i$, which arise from interference with the SM amplitude, play only a minor role, and the constraints are driven by the quadratic and cross terms. This is expected, because at high energies the anomalous contributions predominantly produce longitudinally polarised gauge bosons, whereas the SM amplitude in the same region is dominated by transversely polarised bosons.

The bound on $a_5$ is about 1.5 times stronger than that on $a_4$, in line with Fig.~\ref{fig:distribution}, where $a_5=0.07$ produces about the same excess as $a_4=0.12$. The contours are only slightly tilted since the cross term in Eq.~\eqref{eq:FitFunction} leads to a partial cancellation when both coefficients have the same sign. Because the two operators generate different Lorentz structures in the $WWZZ$ vertex, this correlation is weak, and both coefficients are constrained simultaneously without flat directions.

As a rough check before localising the resonances, we estimate the energy scale at which elastic unitarity for longitudinally polarised WBS is violated for values of $a_4$ and $a_5$ on the contour. Therefore, this should give a probe of the scale at which new physics (resonances in this case) should appear. By the ET, at high energies, the NLO partial waves grow as~\cite{Delgado:2013hxa},
\begin{equation}
t^{(4)}_{00}\simeq\frac{(7a_4+11a_5)\,s^2}{12\pi v^4},\quad t^{(4)}_{11}\simeq\frac{(a_4-2a_5)\,s^2}{24\pi v^4},\quad t^{(4)}_{20}\simeq\frac{(2a_4+a_5)\,s^2}{6\pi v^4}\,. \label{eq:pwgrowth} 
\end{equation}
For coefficients at the edge of the 99.7\% CL region, the unitarity bound $|\text{Re}\,t_{\IJ}|\leq \frac{1}{2}$ is therefore reached already at $\sqrt{s}\approx 0.5$--$1$ TeV, well within the reach of the LHC.\footnote{Elastic unitarity dictates $\text{Im}\, t = |t|^2$, which puts $t$ on a circle of radius $\frac{1}{2}$ centred at $\frac{i}{2}$, so $|\text{Re}\, t| \le \frac{1}{2}$. Ignoring the real part of the LO partial wave, setting $|t^{(4)}_{\IJ}| = \frac{1}{2}$ and solving for $\sqrt{s}$ gives the energy upper bounds at which elastic unitarity holds.} If $a_4$ or $a_5$ took such values, new states would have to appear at or below this scale to restore unitarity. The IAM makes this statement quantitative, as we discuss next.

\subsection{Resonances in longitudinally polarised vector-boson scattering}
\label{sec:resonances}
\begin{figure}[!t]
  \centering
  \includegraphics[width=0.45\textwidth]{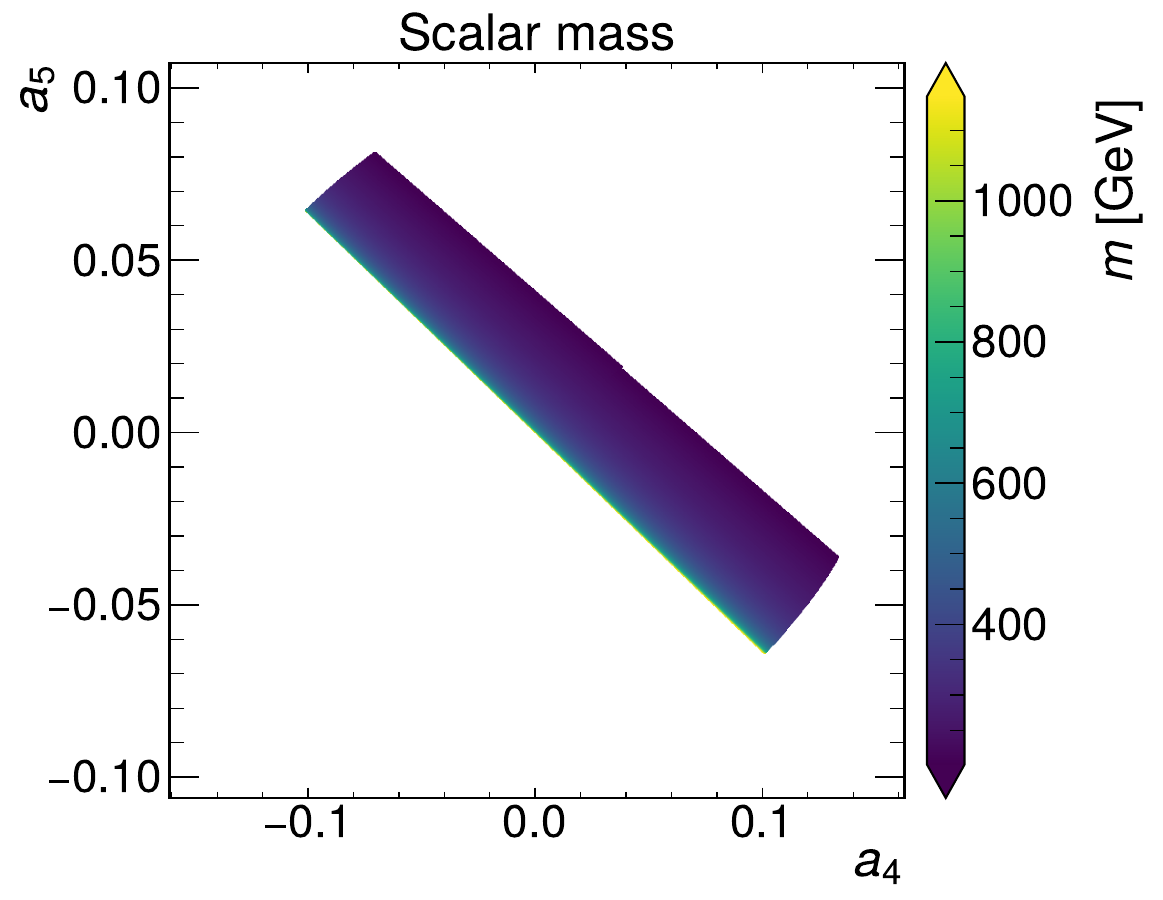}\hspace{0.04\textwidth}%
  \includegraphics[width=0.45\textwidth]{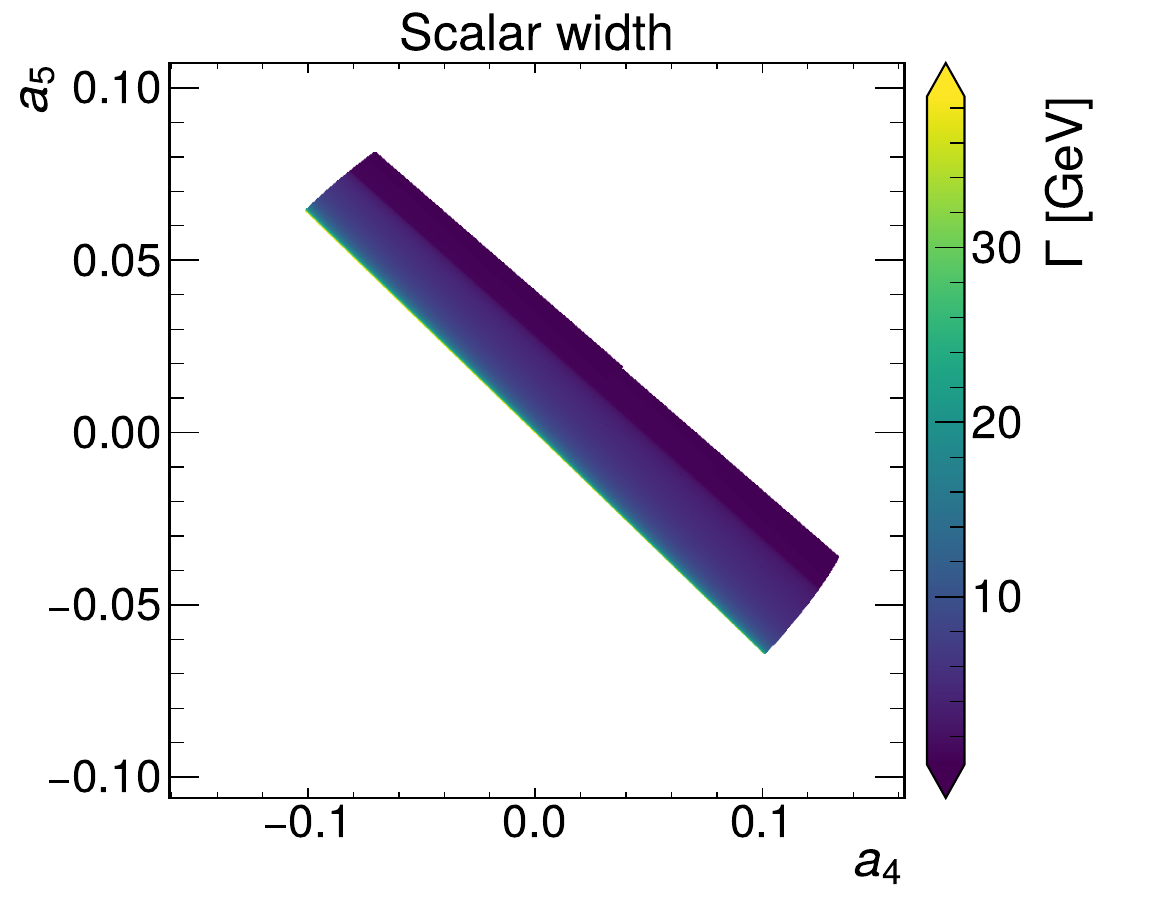}\\[6pt]
  \includegraphics[width=0.45\textwidth]{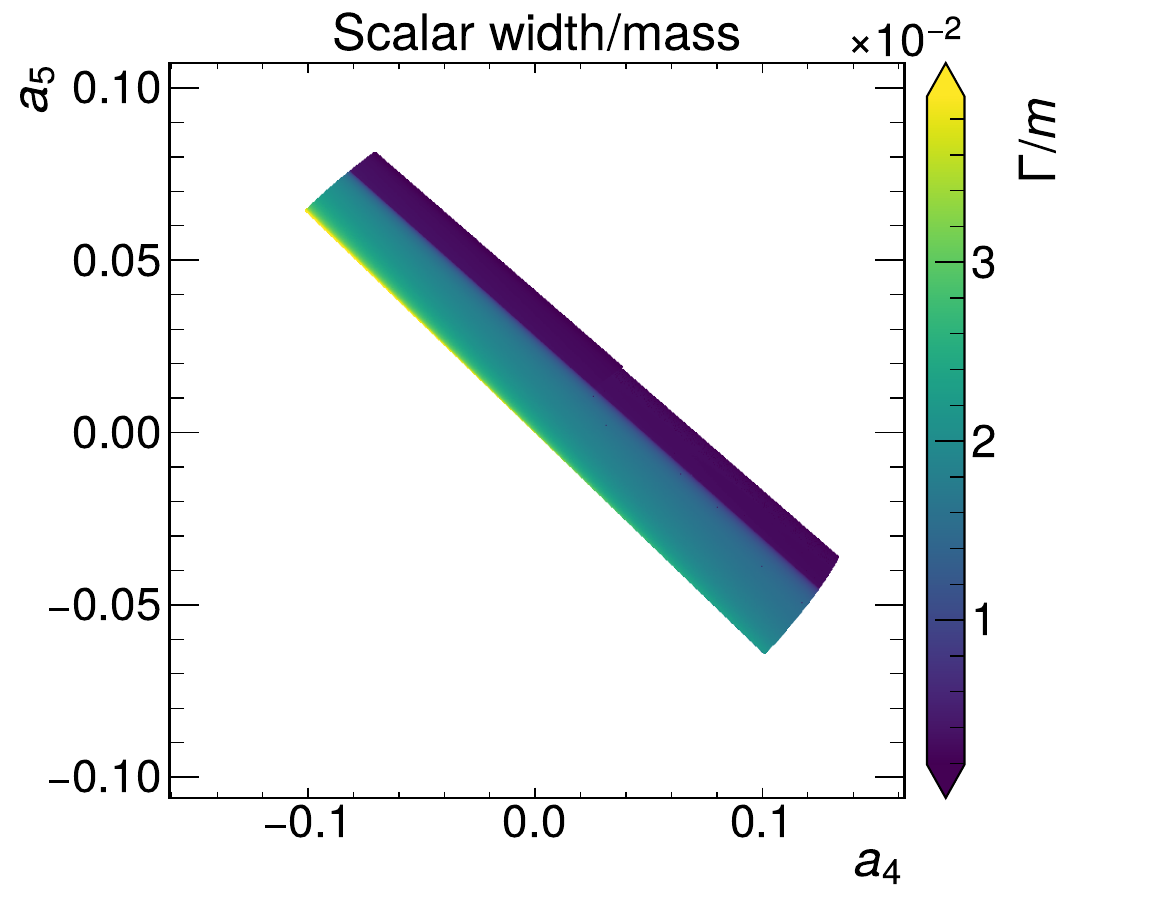}
  \caption{Mass (top left), width (top right) and width-to-mass ratio (bottom) of the scalar ($\IJ=00$) resonances generated by the IAM for $a=b=1$, with $(a_4,a_5)$ scanned over the 99.7\% CL region of Fig.~\ref{fig:contours}.}
  \label{fig:resonances_scalar}
\end{figure}

\begin{figure}[!t]
  \centering
  \includegraphics[width=0.45\textwidth]{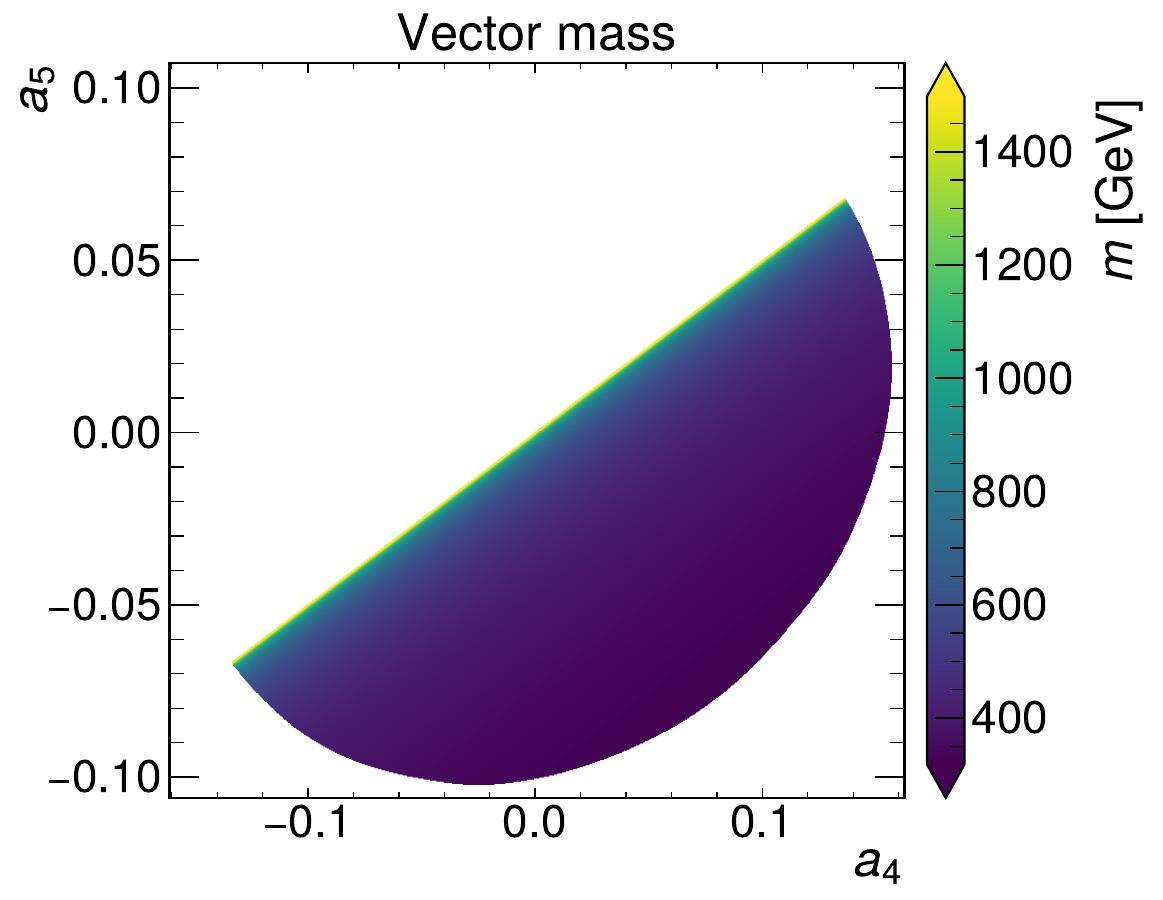}\hspace{0.04\textwidth}%
  \includegraphics[width=0.45\textwidth]{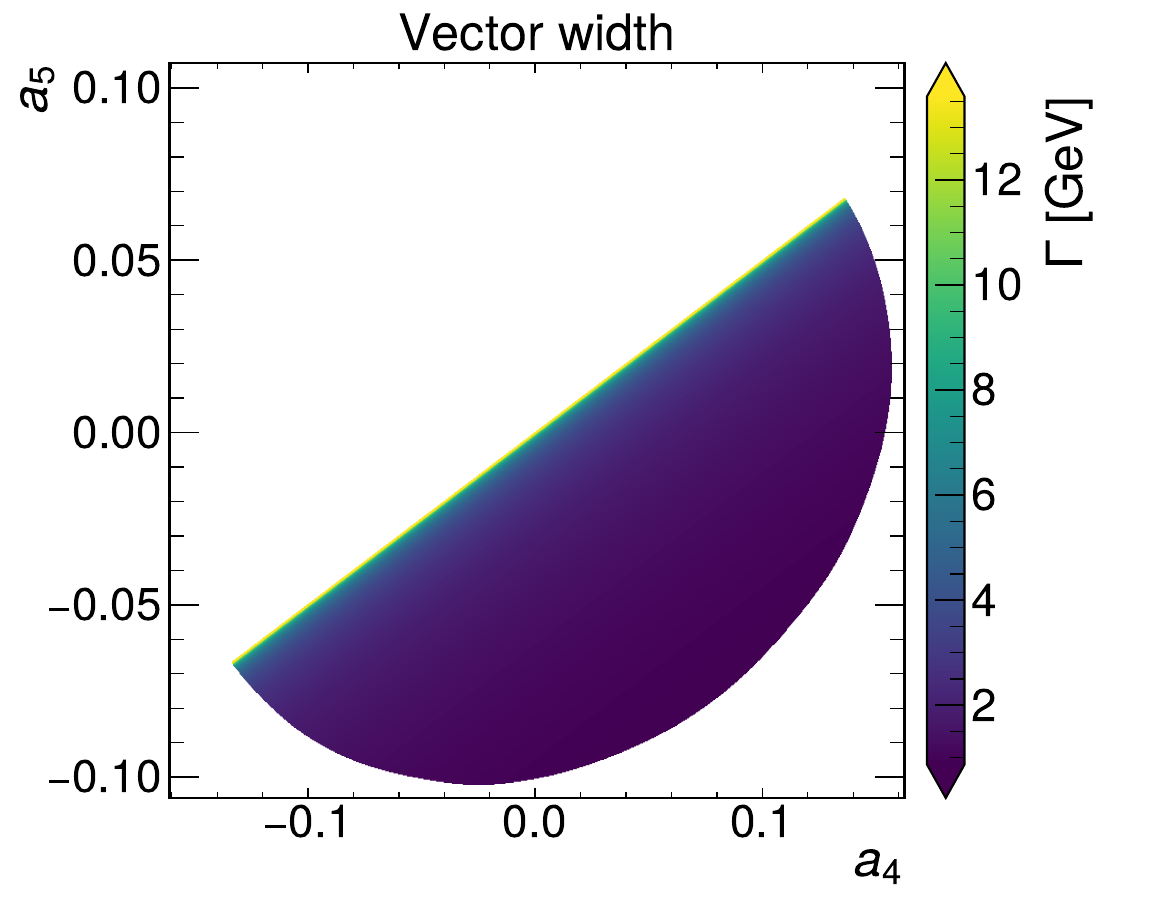}\\[6pt]
  \includegraphics[width=0.45\textwidth]{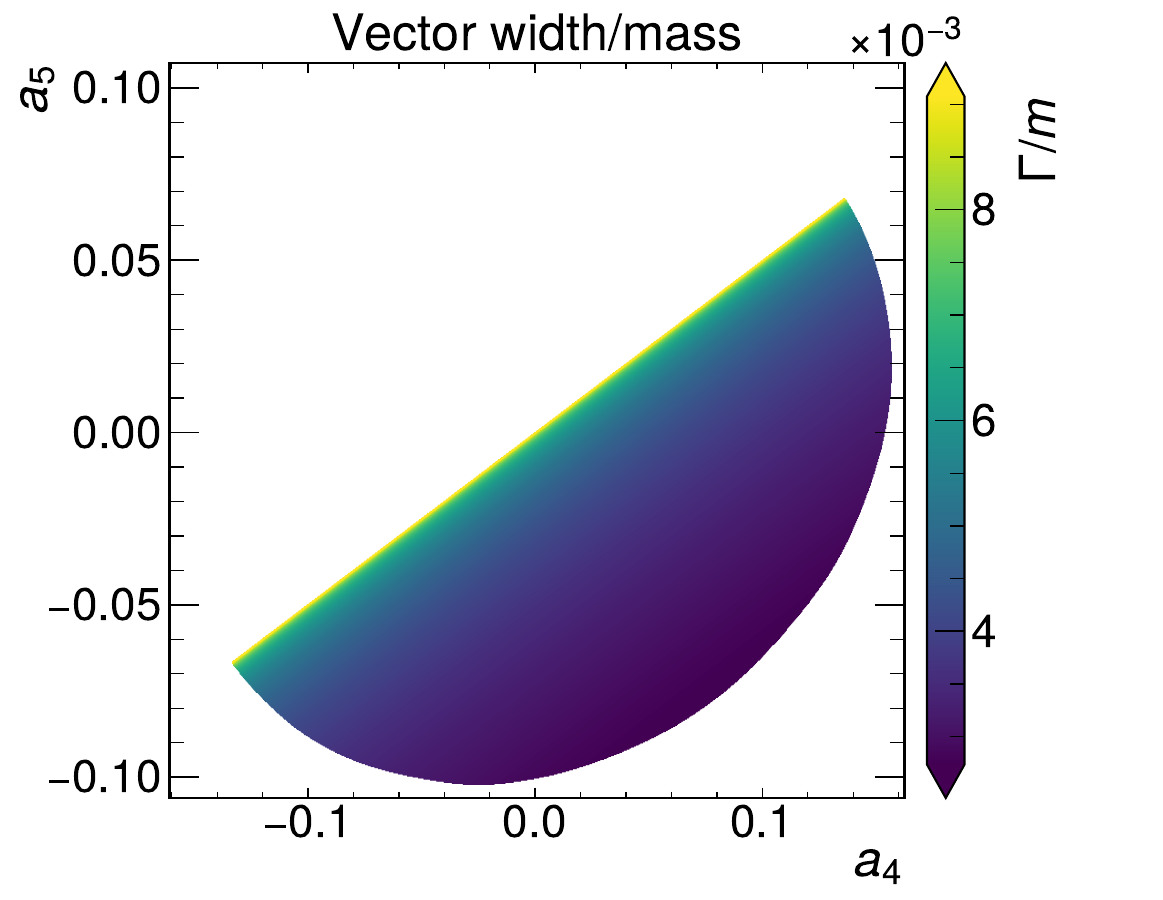}
  \caption{As Fig.~\ref{fig:resonances_scalar}, for the vector ($\IJ=11$) resonances.}
  \label{fig:resonances_vector}
\end{figure}

\begin{figure}[!t]
  \centering
  \includegraphics[width=0.45\textwidth]{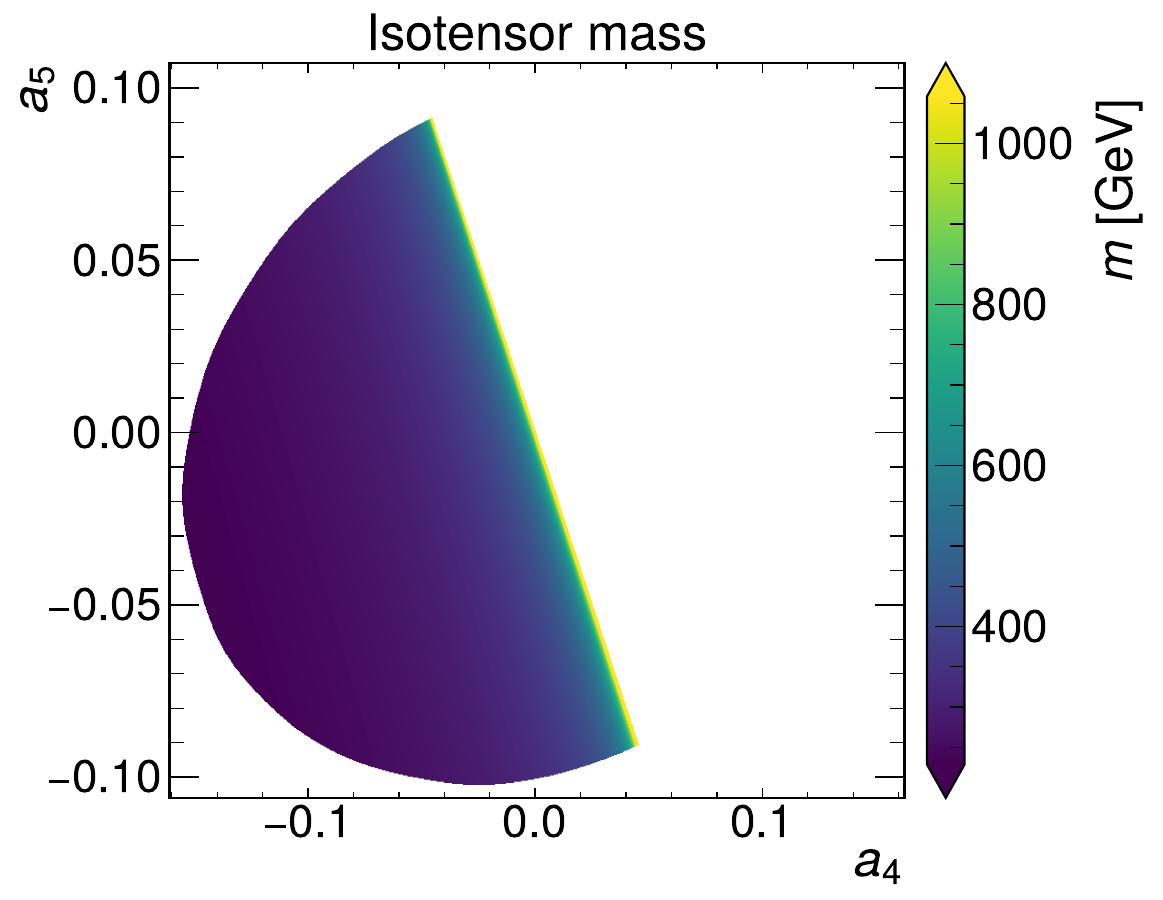}\hspace{0.04\textwidth}%
  \includegraphics[width=0.45\textwidth]{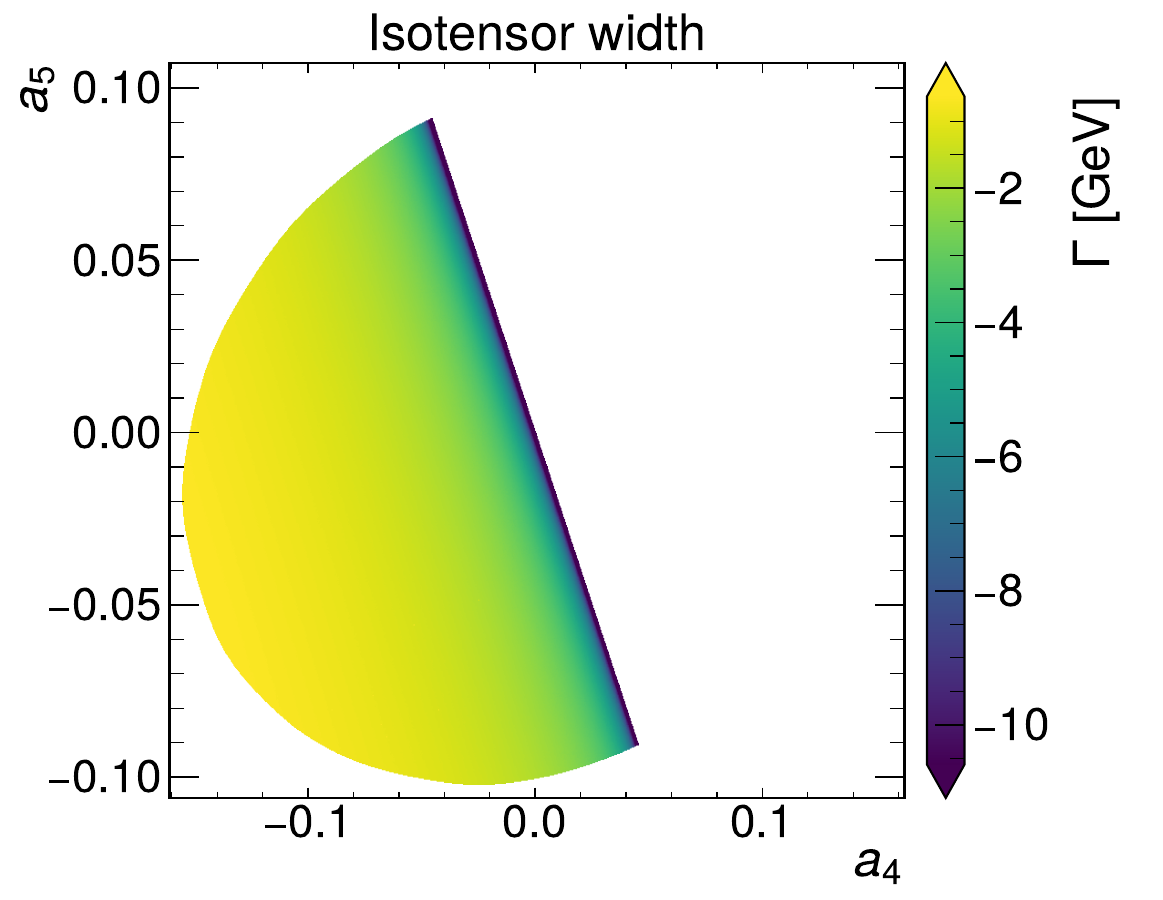}\\[6pt]
  \includegraphics[width=0.45\textwidth]{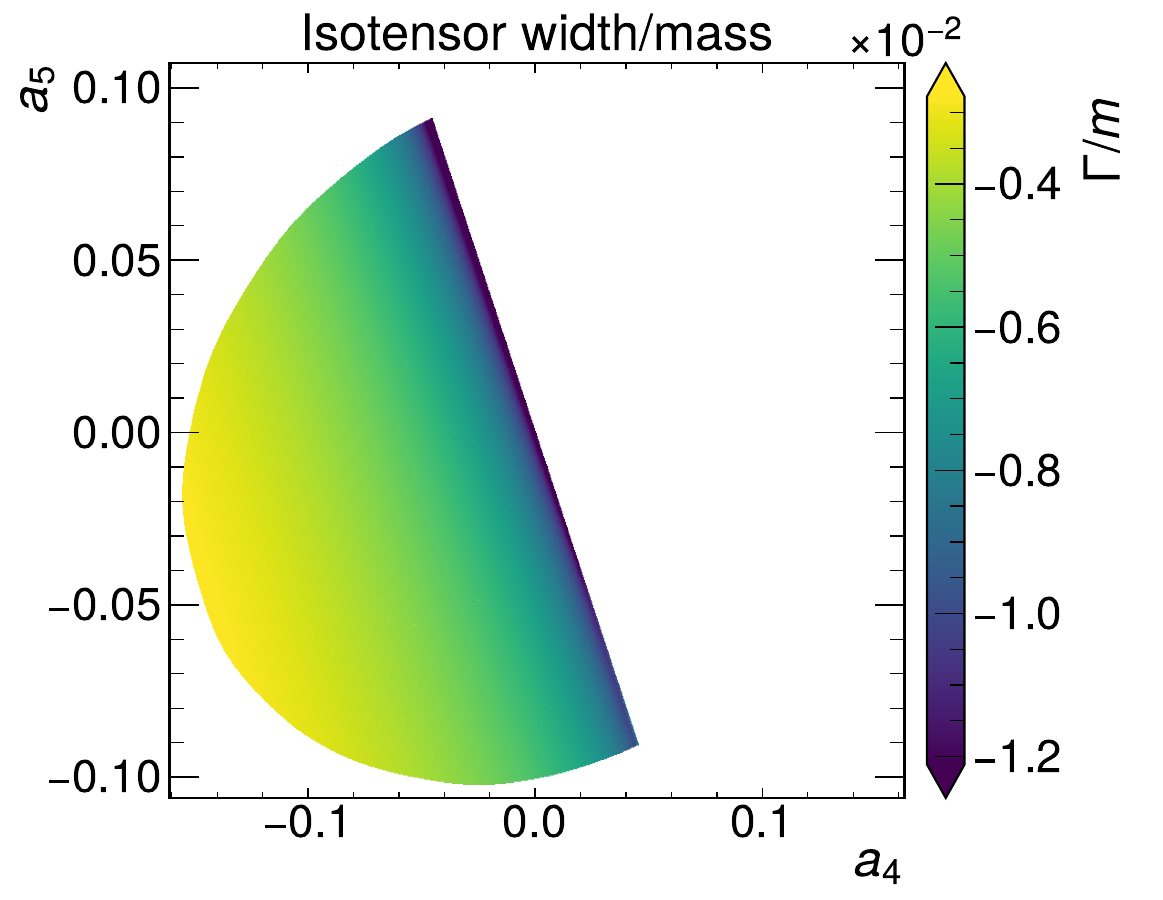}
  \caption{As Fig.~\ref{fig:resonances_scalar}, for the isotensor ($\IJ=20$) resonances, whose widths are negative throughout.}
  \label{fig:resonances_tensor}
\end{figure}

Figures~\ref{fig:resonances_scalar}, \ref{fig:resonances_vector}, \ref{fig:resonances_tensor} show the masses, widths and width-mass ratio of the IAM resonances in the scalar ($\IJ=00$), vector ($\IJ=11$) and tensor ($\IJ=20$) channels inside the $(a_4,a_5)$ 99.7\% CL contour. Whether a resonance appears in a given channel is decided by the sign of the same combination of coefficients that controls the growth of that partial wave in Eq.~\eqref{eq:pwgrowth}. We find a scalar for $7a_4+11a_5>0$, a vector for $a_4-2a_5>0$, and a tensor state for $2a_4+a_5<0$.\footnote{We do not discuss the origin of these sign conditions here and refer the reader to Ref.~\cite{Espriu:2012ih}. The combinations $7a_4 +11a_5$, $a_4-2a_5$, and $2a_4+a_5$ are obtained in the ET limit, Eq.~\eqref{eq:pwgrowth}, whereas our partial waves are computed with massive gauge bosons. They nevertheless remain the relevant combinations in the quasi-exact treatment. Our scan reproduces these boundaries in all three channels.} In each channel, the mass falls as the relevant combination grows.\footnote{A heuristic back-of-the-envelope proof of this scaling with mass could be shown. A resonance could be found when $\text{Re}\, t^{(4)}(s=M^2)=t^{(2)}(s=M^2)$ by elastic unitarity. If $a=b=1$, $t^{(2)}$ is independent of $s$ at high energies and could be taken as constant. Rewriting the RHS of Eq.~\eqref{eq:pwgrowth} as $t^{(4)}_{{\IJ}}= c_{\IJ}s^2$, the resonance mass is therefore proportional to $c^{\frac{-1}{4}}$.} So the tighter the constraints are, the more disfavoured light resonances get. All scalar and vector resonances are relatively narrow, with a width-mass ratio of $\Gamma_S/M_S\lesssim 4\%$ and $\Gamma_V/M_V\lesssim 0.9\%$, respectively, whereas the tensor states have negative widths throughout.

The isotensor states, however, do not correspond to physical particles. In our scan, isotensor poles appear throughout the region $2a_4+a_5<0$, and they all have negative widths. This agrees with earlier IAM analyses of longitudinal gauge-boson scattering with massive gauge bosons~\cite{Espriu:2012ih, Espriu:2014jya}. For SM Higgs couplings, these find that the isotensor channel develops ``false'' resonances with negative widths over a large region of the $(a_4,a_5)$ plane, which must therefore be excluded~\cite{Espriu:2012ih}, and the same excluded region persists for $a<1$~\cite{Espriu:2014jya}. Negative widths violate causality~\cite{Espriu:2014jya} and following   Refs.~\cite{Espriu:2012ih, Espriu:2014jya}, values of $a_4$ and $a_5$ that produce such poles are rejected as unphysical, since no meaningful microscopic theory could give rise to them~\cite{Espriu:2014jya}. We therefore regard the region $2a_4+a_5<0$ as theoretically disfavoured. This conclusion does not rest on the IAM alone. Positivity bounds, which follow from analyticity, unitarity and crossing of the scattering amplitudes, also exclude this region~\cite{Distler:2006if,Pich:2016lew}. As a result, about half of the 99.7\% CL region of Fig.~\ref{fig:contours} is disfavoured on theoretical grounds, with the relevant region shaded in Fig.~\ref{fig:contours}.

In the remaining, physically acceptable part of the allowed region, both scalar and vector resonances can occur. Scalar resonances populate the region above the line $7a_4+11a_5=0$. Their masses range from 200 GeV to about 1150 GeV, with widths from below 1 GeV to roughly about 30 GeV for most evaluated points. The lighter states are the narrowest ($\Gamma_S/M_S\lesssim 1\%$ for $M_S<300$ GeV), while heavier states have $\Gamma_S/M_S\approx 1$--$4\%$. For larger values of $7a_4+11a_5$ (above about $0.5$), the scalar pole moves below $200$ GeV, the lower edge of our scan, towards the $W^+W^-$ threshold. Vector resonances exist throughout the half-plane $a_4>2a_5$, with masses between 350 GeV and 1.5 TeV on our grid. Heavier vectors require a very small positive $a_4-2a_5$ that is below the resolution of our scan. Their widths, between 1 and 14 GeV, grow roughly exponentially, but remain below $1\%$ of the mass.

Our analysis constrains these a priori generic resonances to be in the weakly coupled regime, where the narrow width approximation is sufficiently motivated. This will enable us to compare these indirect constraints with direct resonance searches as they are performed by the experiments. In parallel, this will enable us to comment on the complementarity of these approaches. Our $WWZ$ constraints exclude only vector states lighter than about 350 GeV. Since the rate at which a resonance is produced in WBF scales with $\Gamma/M$ (see Sec. \ref{sec:LHC_resonances}), these extremely narrow vectors are much harder to produce than the scalars (their weak couplings suppress the production cross section). In practice, the scalar resonances are therefore the phenomenologically most relevant states, and we concentrate on them in the following.

\subsection{Comparison with LHC resonance searches}
\label{sec:LHC_resonances}

A model-independent description of a new scalar coupled to the HEFT degrees of freedom is provided by extended HEFT~\cite{Arcadi:2025sqc}, in which the relative rates in diboson, $\tau\tau$ and $\gamma\gamma$ final states carry information on the origin of the scalar. Nevertheless, to a good approximation, the IAM scalar could be considered as a custodial, fermiophobic, isosinglet that only couples to pairs of longitudinal gauge bosons. It is produced mainly in weak boson fusion (WBF) and decays to $W^+W^-$ and $ZZ$, similar to a heavy SM-like Higgs boson. It is therefore directly targeted by the ATLAS and CMS searches for heavy neutral scalars decaying into $WW$ or $ZZ$ with a WBF production category. These include the ATLAS searches in the $ZZ \to 4\ell$ and $ZZ \to \ell\ell\nu\nu$ final states~\cite{ATLAS:2020tlo} and in semileptonic $VV$ final states~\cite{ATLAS:2020fry}, both with $139~\text{fb}^{-1}$, and the CMS searches in the $ZZ$~\cite{CMS:2018amk} and $WW$~\cite{CMS:2019bnu} channels. Together, these cover masses from about 200 GeV to several TeV, which spans the full mass range of the IAM scalars. For instance, the ATLAS $ZZ$ search sets 95\% CL upper limits on $\sigma(\text{WBF})\times\text{Br}(S\to ZZ)$ that range from 87 fb at 255 GeV to 1.5 fb at 1.8 TeV~\cite{ATLAS:2020tlo}. 

Two features of the IAM scalars limit how directly these results can be applied. The first is the width. The WBF limits above assume a narrow resonance, $\Gamma/M<0.5\%$, and the large-width hypotheses (up to 15\%) are considered only for gluon-fusion production~\cite{ATLAS:2020tlo}. Most IAM scalars heavier than about 300 GeV have $\Gamma_S/M_S\approx 1 - 4\%$. This is too broad for the narrow-width limits to apply directly within the strict definitions of ATLAS, but narrow enough that a Breit–Wigner line shape, together with its interference with the SM $VV$ continuum, gives an adequate description, as in the arbitrary-width treatment of~\cite{CMS:2018amk}. The second is the production rate. For a resonance that decays predominantly into gauge-boson pairs, the WBF cross section is proportional to $\Gamma(S\to VV)/M_S$ multiplied by the $VV$ luminosity at $\hat{s}=M_S^2$~\cite{Pappadopulo:2014qza}, which falls steeply with mass. The small widths of the IAM scalars, combined with this falling luminosity, imply modest rates. Searches optimised for heavy Higgs-like states are therefore expected to be sensitive mainly to the lighter part of the IAM spectrum, and to the part of the scalar band where the width is largest. The two approaches are complementary in the sense that the non-resonant $WWZ$ analysis constrains the whole $(a_4,a_5)$ plane regardless of the resonance properties, whereas direct searches probe only the thin band in which a scalar pole exists, but can do so up to much higher masses.

For the other channels, the absence of physical isotensor resonances is consistent with the null results of WBF searches for singly and doubly charged scalars decaying into $W^\pm Z$ and $W^\pm W^\pm$~\cite{CMS:2021wlt}. These states carry the same quantum numbers as the $\IJ=20$ channel, e.g. the custodial quintuplet of the Georgi–Machacek model. Vector triplets produced in WBF and decaying to $W^\pm Z$ or $W^+ W^-$ are covered by the ATLAS semileptonic search~\cite{ATLAS:2020fry}, but the very small widths of the IAM vectors imply even smaller production rates than for the scalars.

\begin{figure}[!t]
		\centering
		\includegraphics[width=0.6\textwidth]{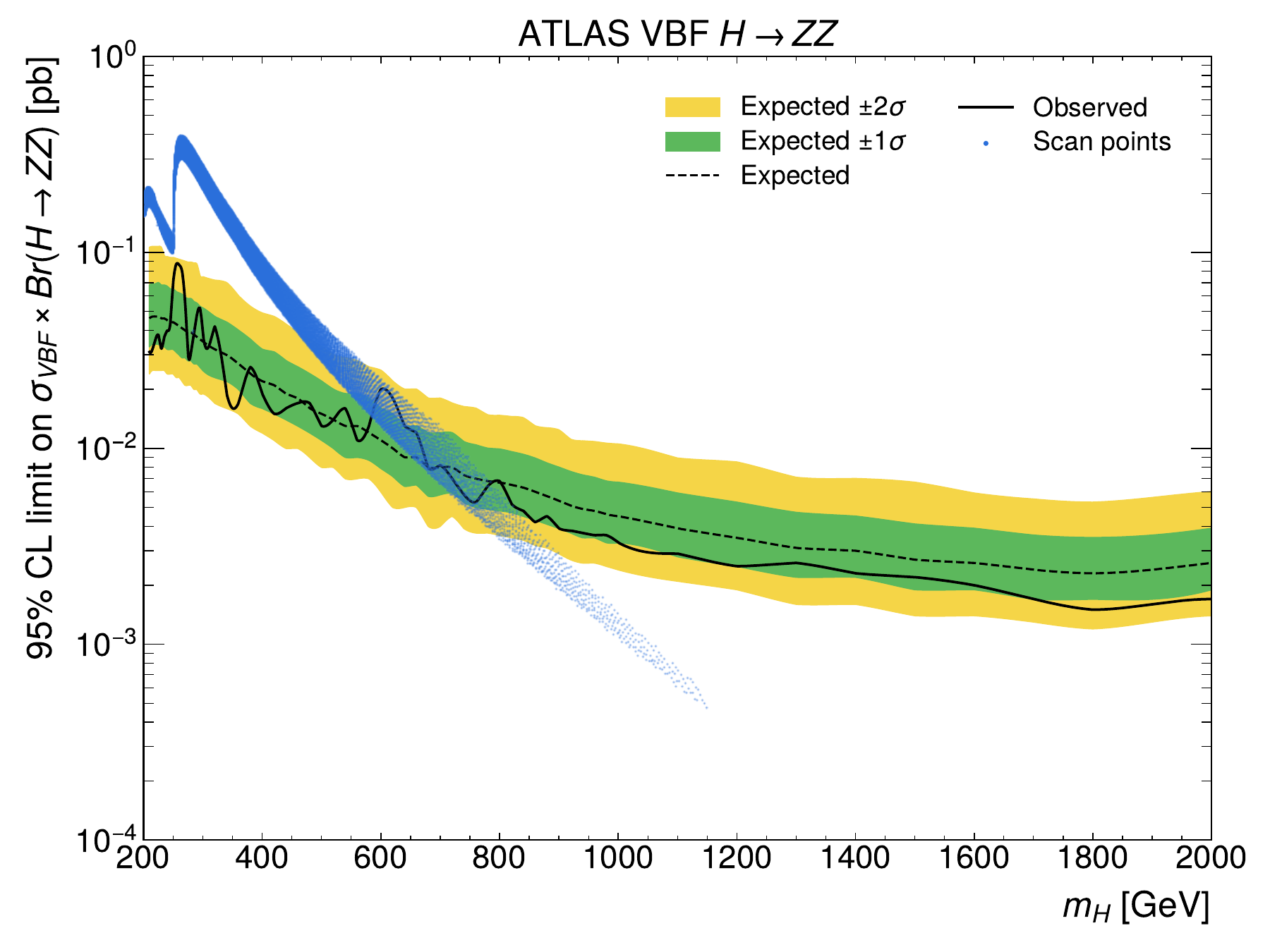}
		\caption{Predicted $\sigma(\text{WBF})\times\text{Br}(S\to ZZ)$ of the IAM scalars in our $(a_4,a_5)$ scan, from Eq.~\eqref{eq:vbf_rescaling} (blue points), compared with the observed (solid) and expected (dashed) 95\% CL upper limits of the ATLAS search for a narrow scalar produced in WBF and decaying to $ZZ$, combining the $4\ell$ and $\ell\ell\nu\nu$ final states~\cite{ATLAS:2020tlo}. The limits are taken from HEPData and interpolated between the published mass points. The green and yellow bands show the $\pm1\sigma$ and $\pm2\sigma$ uncertainties of the expected limit.}
		\label{fig:vbf_limits}
\end{figure}

To quantify the production-rate argument for the scalars, we estimate the WBF rate of every scalar in our scan and compare it with the WBF limits of the ATLAS $ZZ$ search, which combine the $4\ell$ and $\ell\ell\nu\nu$ final states~\cite{ATLAS:2020tlo}. We assume that $S$ is produced only in WBF and decays only to $WW$ and $ZZ$, so that $\Gamma_S=\Gamma(S\to VV)$. Since the WBF rate is proportional to $\Gamma(S\to VV)$, we rescale the WBF cross section of a heavy SM-like Higgs boson $H$ of the same mass~\cite{LHCHiggsCrossSectionWorkingGroup:2016ypw} by the ratio of the $VV$ partial widths, and fix the $ZZ$ fraction by custodial symmetry, as for $H$,
\begin{multline}
		\sigma(pp\to S jj,\text{WBF})\times\text{Br}(S\to ZZ)\\=\sigma_H(pp\to H jj,\text{WBF})\,\frac{\Gamma_S}{\Gamma(H\to VV)}\,\frac{\text{Br}(H\to ZZ)}{\text{Br}(H\to W^+W^-)+\text{Br}(H\to ZZ)}\,.
		\label{eq:vbf_rescaling}
\end{multline}
All $H$ quantities are evaluated at $M_H=M_S$, and the branching ratios and $\Gamma(H\to VV)=\Gamma(H\to W^+W^-)+\Gamma(H\to ZZ)$ are computed with \textsc{Hdecay}~\cite{Djouadi:1997yw}. Figure~\ref{fig:vbf_limits} compares the result with the ATLAS limits. All scalars lighter than about 550~GeV lie well above both the observed and the expected limits. Their rate falls faster with mass than the observed or expected cross section limits do, and the scan-point band crosses the expected limit at $M_S\approx600-800~\text{GeV}$. So, in general, scalars lighter than about $600-800~\text{GeV}$ are excluded, since these states are produced frequently enough to be seen in the current data. Most of the scalars below the mass threshold arise from parameter points inside the 99.7\% CL region of Fig.~\ref{fig:contours}, while the direct resonance search constrains the parameter space to a tiny band $7a_4+11a_5 \lesssim 0.01$. For comparison, the 99.7\% CL contour constrains the same ($a_4$, $a_5$) linear combination up to about $1.3$. If the narrow-width limits applied directly, the resonance search in $S\to ZZ$ alone would therefore constrain the region $7a_4+11a_5>0$ considerably more strongly than our $WWZ$ analysis.

The two approaches constrain different directions in the ($a_4$,$a_5$) plane. The mass of the scalar, and with it its WBF rate, is controlled mainly by the distance from the line $7a_4+11a_5=0$. Within the narrow-width approximation, the resonance search would therefore confine the scalar region to a narrow strip along this line, in which $M_S$ lies above the crossing at about $600-800~\text{GeV}$, but it would not constrain how far this strip extends. This is where the non-resonant triboson analysis is complementary. Its contours cut the line $7a_4+11a_5=0$ at finite values of $a_4$ and $a_5$ and therefore close the strip, while in the direction perpendicular to the line they are much weaker than the resonance search. Our scan covers only the 99.7\% CL region of Fig. \ref{fig:contours}. Extending it beyond the contours would add points on both sides of the crossing in Fig. \ref{fig:vbf_limits}. Points far from the line give light scalars, which the resonance search also excludes as long as $M_S$ stays within its mass range. Points close to the line but outside the contours give heavy scalars, which lie below the ATLAS cross section limits and are excluded only by the indirect EFT measurement.

This comparison is indicative only, and the width discussed above is its main limitation. Near the crossing, the scalars have $\Gamma_S/M_S\approx2$--$4\%$, whereas the ATLAS WBF limits hold for $\Gamma/M<0.5\%$. In addition, Eq.~\eqref{eq:vbf_rescaling} assumes that $S$ couples to gauge-boson pairs with the same structure as a heavy SM-like Higgs boson, so that its WBF rate is fixed by its partial width. For a state generated dynamically in $V_LV_L$ scattering, this is an approximation. A dedicated recast with the full IAM line shape would remove these assumptions, but is beyond the scope of this work. 

Including further channels would strengthen both sides of this comparison. On the resonance side, custodial symmetry fixes $\text{Br}(S\to WW)\approx 2\,\text{Br}(S\to ZZ)$, so the WBF searches for $S\to W^+W^-$~\cite{CMS:2019bnu} or the more general VV channels ~\cite{ATLAS:2020fry} probe a larger signal rate, although with larger backgrounds. Combining them with the $ZZ$ channel would in principle move the crossing to higher masses, but only moderately, because the scalar rate falls steeply with mass. In our scan, a twofold gain in sensitivity shifts the crossing by about $150~\text{GeV}$. On the non-resonant side, $a_4$ and $a_5$ also enter $WWW$, $WZZ$ and $ZZZ$ production. The fully leptonic $WZZ$ and $ZZZ$ final states have even lower rates than $WWZ$ but cleaner signals, while $WWZ$ with alternative decay channels and $WWW$ have larger rates but much larger backgrounds~\cite{ref:ATLASVVZ}. In principle, most of the sensitivity in triboson channels is limited by the few events in the high-energy tail, and the classic trade-off between the cross section and backgrounds makes a straightforward claim about the most sensitive channel to $a_4$ and $a_5$ difficult to pose without a dedicated study. Nevertheless, a combined $VVV$ fit should in general improve sensitivity (we leave this for the future).

\section{Conclusions}
\label{sec:conc}
The current lack of evidence for physics beyond the Standard Model has led to an increasing reliance on model-independent interpretation, primarily by means of Standard Model effective theory. Higgs effective field theory has been considered to a lesser extent, although it can be technically advantageous~\cite{Helset:2020yio,Herrero:2022krh}. That said, in the production modes with considerable missing energy and multiple final-state electroweak bosons as considered here, the experimental sensitivity to additional resonances can be low, and the inclusion of higher-chiral dimension electroweak HEFT coefficients becomes relevant. 

The size of the constraints on higher-chiral HEFT coefficients, when taken at face value, can be correlated with resonances that mend their high-energy effects. This has a long history for  AdS/CFT-type models of composite, narrow resonances~\cite{Birkedal:2004au,Fabbrichesi:2007ad,Falkowski:2007iv,Cheung:2008zh,Barbieri:2008cc,CarcamoHernandez:2010qxf,Bellazzini:2012tv,Chang:2013aya,Espriu:2014jya,Fleper:2016frz,BuarqueFranzosi:2017prc,Englert:2026hlr}. This is particularly relevant when Higgs coupling modifications induced unitarity violation which requires the appearance of new states in the WBF amplitude to maintain perturbativity. This observation enables robust predictions of renormalisable models such as Higgs-sector extensions, but also for composite Higgs models. Close to the alignment limit (suggested by current LHC observations), EFT-related continuum effects are statistically challenging to observe, given the expected experimental uncertainties at the LHC. This raises the question of how much unitarisation can play a phenomenological role in the motivated alignment limit, when other EFT sources of unitarity violation are present. A priori, these can amount to experimental challenges, as unitarity restoration might happen via wide, strongly interacting states. To this end, we have employed the IAM to model these effects, enabling us to tension indirect against direct proxy channels to clarify whether the EFT programme can indeed successfully precurse resonance discovery under the broad assumption of IAM unitarity. Whilst we do not consider every single individual channel that could provide sensitivity, the phenomenologically emerging picture is similar to Higgs-based unitarity violation that predominantly favours WBF machines (i.e. hadron and high-energy muon colliders). Multi-boson channels carry highly relevant information through their broad insensitivity to Higgs contributions in the parameter regions we consider. However, the direct search limits that unitarity correlates with as {\emph{single}} WBF resonances are stronger. Correlating non-resonant with resonant new physics via the IAM (an expansion in momentum) pushes the resonance phenomenology increasingly towards the narrow-width regime as the new states become more weakly coupled. In the case discussed in this work, this is a statement about the quality of interpretation that can be achieved in targeted multi-boson final states. This finding agrees with the holographic approaches to electroweak symmetry breaking where they emerge as part of the underlying $N\gg 1$ assumption.

\subsection*{Acknowledgements}
We are grateful to Dom\`enec Espriu, Mar\'ia J.~Herrero, Federico Mescia and Claudia Garc\'ia-Garc\'ia for providing the code we used to locate the IAM resonances, and for valuable discussions on the quasi-exact implementation of the IAM. We also thank Mohamed Aly for help in setting up the limit-setting framework and for insightful discussions on frequentist statistics beyond the asymptotic limit.
A. is supported by the Deutsche Forschungsgemeinschaft (DFG, German Research Foundation) under grant 396021762 — TRR 257. 
K.K. is supported by a University of Manchester Faculty of Science and Engineering doctoral scholarship.
A.O. is supported by the UK's Science and Technology Facilities Council (STFC) under grant ST/W000601/1.

\appendix
\section{Limit setting: Method of toys and contour finding}
\label{appendix:limit_setting}
The power of the method of toys comes from inferring the distribution of the test statistic by generating pseudo--experiments (or toys) rather than assuming it, which makes the results of such a method widely accepted as rigorous. Unfortunately, this comes at a computational cost, as should become evident later. To compute the $p$--value at a given point in the POI space, $p(\mathbf{a}_0)$, using toys, the prescription is as follows:
\begin{enumerate}[label=\Roman*]
\item For each toy $t$, instead of taking $n_k$ as the SM yield, $n^{(t)}_k$ was drawn at random from a Poisson distribution of mean ${\d\sigma_k}/{\d\Theta}(\mathbf{a}_0)$, computed from Eq.~\eqref{eq:FitFunction}.
\item With the drawn $n^{(t)}_k$, the test statistic for each toy, $q^{(t)}(\mathbf{a}_0)$, was computed by profiling.
\item Common to all toys, a $q_{\text{asimov}}(\mathbf{a}_0)$ was calculated once using $n_k$ as the SM prediction as before. This $n_k$ was determined by an independently generated dataset called an \emph{asimov} dataset. For this study, only one asimov dataset was generated and used for all computations of the $p$--value.
\item $p(\mathbf{a}_0)$ was then determined as the fraction of toys that satisfy $q^{(t)}(\mathbf{a}_0) \geq q_{\text{asimov}}(\mathbf{a}_0)$.
\end{enumerate}
Setting limits on $(a_4, a_5)$ thus boils down to finding the contour of these coefficients that satisfy $p(\mathbf{a})$ corresponding to some statistical significance, chosen at 95\% and 99.7\% in this work. The number of toys generated for each evaluation of $p(\mathbf{a})$ was chosen to be $10^5$.

Mapping the 95\% (99.7\%) confidence-level exclusion contour in the $(a_4,a_5)$ plane amounts to locating the level set where the toy-based $p$-value equals the target value $p_0=$ 0.05 (0.003). Since each $p$-value involves a high computational cost of likelihood profiling for each pseudo--experiment, a dense scan of the plane is prohibitive. We instead treat the mapping $\mathbf{a}\equiv(a_4,a_5)\mapsto p(\mathbf{a})$ as an unknown function to be learned from a small number of evaluations, and model it with a Gaussian process (GP) regressor~\cite{ref:Rasmussen2006}, implemented using the \texttt{GaussianProcessRegressor} class of \textsc{scikit-learn}~\cite{ref:Pedregosa2011}. A GP is a nonparametric model that places a probability distribution directly over functions, specified by a mean and a covariance (kernel) function. Its defining property is that the function values at any set of input points are jointly multivariate Gaussian. Conditioning this prior on the observed evaluations yields at every untried point $\mathbf{a}$, a Gaussian posterior whose mean $\hat{y}(\mathbf{a})$ provides the interpolated estimate of the $p$-value and whose standard deviation $s(\mathbf{a})$ quantifies the interpolation uncertainty. This makes the GP well suited to the problem in two ways. Firstly, it imposes no rigid parametric form on the $p$-value surface, so it can reliably reconstruct any smooth but \textit{a priori} unknown response from only a handful of evaluations. Secondly, it supplies a per-point uncertainty, which is essential for the active-learning step below. We stress that the term ``Gaussian'' here refers to this prior over functions, and not to any assumption that the $p$-value itself is normally~distributed.

Active learning is the procedure by which the exclusion contour is found. Ultimately, the goal is to evaluate the $p$--value using toys close enough to the exclusion contour with the least number of iterations until the algorithm converges to the contour. The procedure is initially seeded with a set of computed $\mathcal{O}(10)$ points spanning the region where the contour is expected, and the GP is refit as more evaluations are added. At each iteration, the next pseudo-experiment is placed at the point that is most informative about the target level set, selected by maximising the contour-estimation criterion of~\cite{ref:Ranjan2008}. This criterion is built from the improvement function,
\begin{equation}
  I(\mathbf{a}) = \epsilon^2(\mathbf{a})
  - \min\!\left\{\big(\hat{y}(\mathbf{a})-p_0\big)^2,\,
  \epsilon^2(\mathbf{a})\right\},
  \qquad \epsilon(\mathbf{a}) = \alpha\,s(\mathbf{a})\,,
\end{equation}
where $y(\mathbf{a})$ is randomly sampled from a Gaussian distribution of mean $\hat{y}(\mathbf{a})$ and variance $s^2(\mathbf{a})$. Whereas $\alpha$ is a constant setting the width of the band around the target level, and hence the balance between local exploitation and global exploration. Successive iterations in the parameter space are realised through $\mathbf{a}_{\text{next}} = \arg\max_{\mathbf{a}} \,\mathbb{E}[I(\mathbf{a})]$, where the expected improvement is maximised under the GP posterior, and we give the closed form for the expected improvement for completeness,
\begin{align}
  \mathbb{E}[I(\mathbf{c})] =\;
  &\big[\epsilon^2 - (\hat{y}-p_0)^2 - s^2\big]
    \big(\Phi(u_2)-\Phi(u_1)\big) \nonumber\\
  &+ s^2\big(u_2\,\phi(u_2) - u_1\,\phi(u_1)\big)
  + 2(\hat{y}-p_0)\,s\,\big(\phi(u_2)-\phi(u_1)\big),
\end{align}
with $u_1 = (p_0-\hat{y}-\epsilon)/s$, $u_2 = (p_0-\hat{y}+\epsilon)/s$, where $\phi$ and $\Phi$ are the standard-normal probability density and cumulative distribution functions, respectively, and the dependence on $\mathbf{a}$ of $\hat{y}$, $s$ and $\epsilon$ is suppressed for brevity. The expected improvement is large where the posterior mean lies close to the target level (small $(\hat{y}-p_0)^2$) and where the posterior uncertainty $s$ is large, so sampling is concentrated along the sought contour while poorly constrained regions are still explored. Points are added until the estimated contour stabilises between successive iterations, at which stage the final $p=p_0$ contour is read off from the converged posterior GP surface.

\section{The inverse amplitude method}
\label{appendix:iam}
This appendix gives an overview of the IAM as used in this work: how the tree-level and one-loop contributions are organised into $t^{(2)}$ and $t^{(4)}$, why unitarity fixes the imaginary part of the inverse amplitude, and how the masses and widths of the resonances are obtained. We follow Refs.~\cite{Dobado:1996ps,Delgado:2015kxa} for the general method and Refs.~\cite{Espriu:2012ih,Espriu:2014jya,Delgado:2017cls} for its implementation with massive gauge bosons.

\subsection*{Partial waves and the chiral expansion}
\label{appendix:iam_expansion}
We work in the custodial limit, in which $m_W=m_Z\equiv m_V$, with $a=b=1$ and with $a_4$ and $a_5$ as the only non-zero chiral dimension-four coefficients. Besides providing an exact isospin symmetry, this limit removes photon exchange, whose couplings would make the projection below diverge~\cite{Espriu:2012ih}. In terms of the function $\mathcal{A}$ of Sec.~\ref{sec:heftlag}, the amplitudes of definite custodial isospin $I$ are
\begin{equation}
\begin{split}
	T_0 &= 3\mathcal{A}(s,t,u)+\mathcal{A}(t,s,u)+\mathcal{A}(u,t,s)\,,\\
	T_1 &= \mathcal{A}(t,s,u)-\mathcal{A}(u,t,s)\,,\\
	T_2 &= \mathcal{A}(t,s,u)+\mathcal{A}(u,t,s)\,,
	\label{eq:iam_isospin}
\end{split}
\end{equation}
and are projected onto partial waves of spin $J$ via
\begin{equation}
	t_{\IJ}(s)=\frac{1}{64\pi}\int_{-1}^{1}\mathrm{d}\cos\theta\,P_J(\cos\theta)\,T_I(s,t,u)\,,
	\label{eq:iam_projection}
\end{equation}
with $P_J$ a Legendre polynomial of the $J^\text{th}$ kind, $t=(4m_V^2 - s)(1-\cos\theta)/2$ and $u=(4m_V^2 -s)(1+\cos\theta)/2$. We consider the lowest wave of each isospin: the scalar ($\IJ=00$), the vector ($\IJ=11$) and the $\IJ=20$ wave. The final states quoted in Sec.~\ref{sec:iam} for each of these resonances follow from two symmetries. The longitudinal $W^+$, $W^-$ and $Z$ form a custodial triplet. Each possible value of the total isospin ($I=0,1,2$) of pairs of these particles in the final state can be decomposed via Clebsch-Gordan tables. This fixes which pairs of gauge bosons appear in each isospin channel, while Bose symmetry requires I+J to be even and thus fixes the spin that accompanies each isospin.

The partial waves are expanded in chiral dimension, where every derivative, gauge coupling and mass counts as one power of momentum $p$. Therefore, the truncated HEFT partial wave is given by
\begin{equation}
	t_{\IJ}=t^{(2)}_{\IJ}+t^{(4)}_{\IJ}+\mathcal{O}(p^6)\,,
\end{equation}
where superscripts denote the order in momentum, $t^{(2)}$ contains the tree diagrams built from the chiral dimension-two (LO) Lagrangian, and $t^{(4)}$ contains both the one-loop diagrams built from the chiral dimension-two Lagrangian and the tree diagrams with insertions of chiral dimension-four (NLO) operators. Both contributions belong to the same order because the operators absorb the divergences of the loops. For $a=b=1$ these divergences cancel, so $a_4$ and $a_5$ do not run~\cite{Delgado:2013hxa}. Loops with an insertion of $a_i$ are of order $\mathcal{O}(p^6)$ and are dropped.

A full one-loop calculation with massive external gauge bosons is not available in a form suited to this purpose. We therefore use the ``quasi-exact'' prescription of Refs.~\cite{Espriu:2012ih,Espriu:2014jya,Delgado:2017cls,Garcia-Garcia:2019aio,Espriu:2013fia}, summarised in Tab.~\ref{tab:iam_contributions}, in which only the real part of the loops relies on the equivalence theorem. The real part of the NLO partial wave then reads,
\begin{equation}
	\text{Re}\,t^{(4)}_{\IJ}(s)=a_4F_{\IJ}(s)+a_5G_{\IJ}(s)+\text{Re}\,t^{(4)}_{\IJ,\,\text{loop}}(s)\,,
	\label{eq:iam_ret4}
\end{equation}
where $F_{\IJ}$ and $G_{\IJ}$ follow from the projection of the massive tree amplitudes and reduce to Eq.~\eqref{eq:pwgrowth} at high energies. The loop term is at most a few per cent of $t^{(2)}$ for the parameters of our scan ($m_V=80.4$~GeV, $m_h=125$~GeV, $v=246$~GeV), so $\text{Re}\,t^{(4)}$ is controlled by $a_4$ and $a_5$ unless these are very small.

\begin{table}[t!]
	\centering
	\small{\begin{tabular}{lccl}
		\toprule
		Contribution & Order & Enters & Evaluated with \\
		\midrule
		Tree, $\mathcal{L}_2$: contact, $V$ and $h$ exchange & $p^2$ & $t^{(2)}$ (real) & massive $V_L$ \\
		Tree, $\mathcal{L}_4$: insertions of $\mathcal{O}_4$ and $\mathcal{O}_5$ & $p^4$ & $\text{Re}\,t^{(4)}$ & massive $V_L$ \\
		One loop, $\mathcal{L}_2$: real part & $p^4$ & $\text{Re}\,t^{(4)}$ & Goldstone bosons, $m_V=0$, $m_h\neq0$ \\
		One loop, $\mathcal{L}_2$: imaginary part & $p^4$ & $\text{Im}\,t^{(4)}$ & via relation with $t^{(2)}$ (Eq.~\eqref{eq:iam_perturbative}) \\
		\bottomrule
	\end{tabular}}
	\caption{Assignment of the tree-level and one-loop contributions to the partial waves in the quasi-exact prescription.}
	\label{tab:iam_contributions}
\end{table}

To justify the use of the quasi-exact implementation, for $a=1$, the term of Eq.~\eqref{eq:amp_growth} that grows with $s$ vanishes, so $t^{(2)}$ vanishes in the equivalence-theorem limit, $s\gg m_V^2,m_h^2$, and the IAM of Eq.~\eqref{eq:iam_amplitude} below would be ill-defined~\cite{Delgado:2017cls}. With massive gauge bosons, $t^{(2)}$ is the non-zero tree-level longitudinal amplitude of the SM.

\subsection*{Unitarity order by order}
For elastic processes, the partial-wave S-matrix element is $S_{\IJ}=1+2i\sigma t_{\IJ}$, with the two-body phase-space factor $\sigma(s)=\sqrt{1-4m_V^2/s}$. demanding probability conservation, $|S_{\IJ}|^2=1$, fixes,
\begin{equation}
	\text{Im}\,t_{\IJ}=\sigma\,|t_{\IJ}|^2\,.
	\label{eq:iam_unitarity}
\end{equation}
This is an exact statement about the full amplitude, but the truncated chiral expansion can only satisfy it order by order. Inserting the expansion and matching powers of $p$ yields~\cite{Dobado:1996ps},
\begin{equation}
	\text{Im}\,t^{(2)}_{\IJ}=0\,,\qquad \text{Im}\,t^{(4)}_{\IJ}=\sigma\left(t^{(2)}_{\IJ}\right)^2\,.
	\label{eq:iam_perturbative}
\end{equation}

Both relations could be qualitatively understood with the optical theorem. Since only tree-level diagrams contribute to the leading-order partial wave, it is purely real. The second relation is the optical theorem at lowest order. The first diagrams with an on-shell intermediate state are the one-loop $s$-channel diagrams. Cutting the two internal gauge bosons gives the product of two tree amplitudes, hence the imaginary part of $t^{(4)}$ is proportional to $|t^{(2)}|^2$.

\subsection*{The inverse amplitude}
Equation~\eqref{eq:iam_unitarity} is equivalent to a remarkably simple statement about the inverse amplitude, $\text{Im}\,t^{-1}=-\text{Im}\,t/|t|^2=-\sigma$. The imaginary part of $t^{-1}$ is known exactly to all orders, and only its real part requires the chiral expansion. Dropping the labels $\IJ$, the expansion of the inverse amplitude reads,
\begin{equation}
	\frac{1}{t}=\frac{1}{t^{(2)}}-\frac{t^{(4)}}{\left(t^{(2)}\right)^2}+\mathcal{O}(p^2)\,.
	\label{eq:iam_inverse}
\end{equation}
Here the two relations of Eq.~\eqref{eq:iam_perturbative} play complementary roles. Since $t^{(2)}$ is real, the first term has no imaginary part, and the second term contributes $-\text{Im}\,t^{(4)}/(t^{(2)})^2=-\sigma$. The two terms therefore already saturate the exact imaginary part, and all higher orders can only correct the real part. Truncating Eq.~\eqref{eq:iam_inverse} at this order defines the IAM,
\begin{equation}
	t_{\text{IAM}}=\frac{\left(t^{(2)}\right)^2}{t^{(2)}-t^{(4)}}=\frac{\left(t^{(2)}\right)^2}{t^{(2)}-\text{Re}\,t^{(4)}-i\,\text{Im}\,t^{(4)}}\,.
	\label{eq:iam_amplitude}
\end{equation}
By construction, it satisfies Eq.~\eqref{eq:iam_unitarity} exactly, and it reproduces the chiral expansion at low energies, $t_{\text{IAM}}=t^{(2)}+t^{(4)}+\mathcal{O}(p^6)$.

\bibliography{paper.bbl}

\end{document}